\pdfoutput=1
\documentclass[aps,prl,reprint,superscriptaddress]{revtex4-2}
\usepackage{pifont}
\usepackage[english]{babel}
\usepackage[T1]{fontenc}
\usepackage{microtype}
\usepackage[svgnames]{xcolor}
\usepackage{amsmath,amssymb,braket,slashed,mathrsfs}
\usepackage[only,llbracket,rrbracket]{stmaryrd}
\usepackage{amsthm}
\usepackage{siunitx}
\usepackage{graphicx,booktabs}
\graphicspath{{./figures/}}
\usepackage{hyperref}
\definecolor{linkcolor}{rgb}{.17578125,.1875,.5703125}
\hypersetup{ pdfstartview={FitH}, pdftitle={Multiresolution normalizing flows and training
  critical slowing down}, pdfauthor={Antonin Portelli}, pdfcreator={Antonin Portelli},
  colorlinks=true, linkcolor=linkcolor, citecolor=linkcolor, filecolor=black,
  urlcolor=linkcolor }
\usepackage{cleveref}
\crefformat{section}{Sec.~#2#1#3}
\crefmultiformat{section}{Secs.~#2#1#3}
    { and~#2#1#3}{, #2#1#3}{ and~#2#1#3}
\crefrangeformat{section}{Secs.~#3#1#4\,--\,#5#2#6}
\crefformat{subsection}{Sec.~#2#1#3}
\crefmultiformat{subsection}{Secs.~#2#1#3}
    { and~#2#1#3}{, #2#1#3}{ and~#2#1#3}
\crefrangeformat{subsection}{Secs.~#3#1#4\,--\,#5#2#6}
\crefformat{subsubsection}{Sec.~#2#1#3}
\crefmultiformat{subsubsection}{Secs.~#2#1#3}
    { and~#2#1#3}{, #2#1#3}{ and~#2#1#3}
\crefrangeformat{subsubsection}{Secs.~#3#1#4\,--\,#5#2#6}
\crefformat{appendix}{Appendix~#2#1#3}
\crefmultiformat{appendix}{Appendices~#2#1#3}
    { and~#2#1#3}{, #2#1#3}{ and~#2#1#3}
\crefrangeformat{appendix}{Appendices~#3#1#4\,--\,#5#2#6}

\let\crefoldappendix\appendix
\renewcommand{\appendix}{\crefalias{section}{appendix}%
  \crefalias{subsection}{appendix}\crefalias{subsubsection}{appendix}\crefoldappendix}
\crefformat{figure}{Fig.~#2#1#3}
\crefmultiformat{figure}{Figs.~#2#1#3}
    { and~#2#1#3}{, #2#1#3}{ and~#2#1#3}
\crefrangeformat{figure}{Figs.~#3#1#4\,--\,#5#2#6}
\crefformat{table}{Table~#2#1#3}
\crefmultiformat{table}{Tables~#2#1#3}
    { and~#2#1#3}{, #2#1#3}{ and~#2#1#3}
\crefrangeformat{table}{Tables~#3#1#4\,--\,#5#2#6}
\crefformat{equation}{Eq.~(#2#1#3)}
\crefmultiformat{equation}{Eqs.~(#2#1#3)}{ and~(#2#1#3)}{, (#2#1#3)}{ and~(#2#1#3)}
\crefrangeformat{equation}{Eqs.~(#3#1#4)--(#5#2#6)}

\newcommand{\eg}{\textit{e.g.}~}
\newcommand{\ie}{\textit{i.e.}~}

\renewcommand{\epsilon}{\varepsilon}

\DeclareSIUnit\ev{\electronvolt}
\DeclareSIUnit\fm{\femto\metre}
 
\DeclareMathOperator{\var}{var}
\DeclareMathOperator{\cov}{cov}
\DeclareMathOperator{\ESS}{ESS}
\DeclareMathOperator{\VLW}{VLW}
\makeatletter%
\begin{document}
  \title{Multiresolution normalizing flows and training critical slowing down}
  \author{Antonin Portelli}\email{antonin.portelli@ed.ac.uk}\affiliation{School of Physics and Astronomy, The University of Edinburgh, James Clerk Maxwell Building, Peter Guthrie Tait Road, Edinburgh EH9 3FD, UK}
  \begin{abstract}
    Normalizing flows have emerged as a promising machine-learning technique to escape
    critical slowing down in lattice field theory. We show that the problem resurfaces in
    their training: in two-dimensional $\phi^4$ theory, flows built from standard affine
    coupling layers learn the long-distance physics increasingly poorly as the correlation
    length grows, for a given training budget. We propose a new class of models, multiresolution flows,
    which generate the field scale by scale with the wavelet transform, learn the
    long-distance physics equally well at all correlation lengths with the same training
    budget, and, after reweighting, give exact results at correlation lengths above a
    thousand lattice spacings.
  \end{abstract}
  \maketitle
  \paragraph*{Introduction.---}
  Markov chain Monte Carlo (MCMC) algorithms, such as the Metropolis
  algorithm~\cite{Metropolis:1953am} or Hybrid Monte Carlo (HMC)~\cite{Duane:1987de}, are
  the standard tools for the non-perturbative study of lattice field theories. However,
  they suffer from \emph{critical slowing down} when the theory is simulated close to a
  critical point, which in lattice field theory includes the continuum limit (see, \eg
  Ref.~\cite{Wolff:1989wq}). More precisely, the integrated autocorrelation time $\tau$ of
  the chain grows like $(\xi/a)^z$, where $\xi$ is the correlation length, $a$ the
  lattice spacing, and $z$ is the dynamical critical exponent, typically $z\simeq2$ for
  local algorithms. The cost of independent configurations therefore increases
  dramatically as the system approaches criticality. For spin models, cluster
  algorithms~\cite{Swendsen:1987ce,Wolff:1988uh} remove critical slowing down almost
  entirely, and embedding Ising variables into scalar $\smash[t]{\phi^4}$ theory~\cite{Brower:1989mt}
  or multigrid updates~\cite{Goodman:1986pv} reduce it substantially. However, critical
  slowing down remains an open problem in gauge theories, and is currently one of the main obstacles to precise
  lattice quantum chromodynamics (QCD) simulations. Indeed, topological modes decorrelate
  much more slowly than quasi-Gaussian modes~\cite{DelDebbio:2004xh}, with an effective
  exponent $z\simeq5$ for the squared topological charge in HMC
  simulations~\cite{Schaefer:2010hu}. As a consequence, state-of-the-art simulations with
  periodic boundary conditions struggle to reach lattice spacings below
  $\sim\qty{0.05}{\fm}$~\cite{Luscher:2012av,Finkenrath:2023sjg}. This is a major barrier
  for simulating physical bottom quarks, and more generally for high-precision Standard
  Model predictions.

  We first summarize the physical origin of critical slowing down. In lattice field
  theory, we aim to sample field configurations $\phi$ with the probability density
  $p(\phi)=\smash{e^{-S(\phi)}}/\mathcal{Z}$, where $S$ is the action of the theory and
  $\mathcal{Z}$ its partition function. MCMC proposals with a reasonable
  acceptance rate only change the field slightly: locally for Metropolis updates, and through a molecular
  dynamics in which long-wavelength modes evolve slowly for HMC. Close to criticality,
  such long-wavelength fluctuations dominate the physics, and the chain mostly explores
  small variations around a configuration whose large-scale structure evolves very slowly.

  Normalizing flows~\cite{Albergo:2019eim,Kanwar:2020xzo,Albergo:2022qfi} generate
  independent configurations, and therefore do not suffer from critical slowing down once
  trained. Their training,
  however, is itself an iterative process, and Ref.~\cite{DelDebbio:2021qwf} found that,
  for flows built from affine coupling layers, the training cost needed to reach a given
  sampling efficiency grows very quickly towards the continuum limit, and that more
  flexible models of the same type do not improve their efficiency. In this Letter, we
  study how this behavior depends on the structure of the flow, and show that, when the same layers are distributed
  across the scales of the field, the quality reached for a given training budget no
  longer depends on the correlation length.
  \begin{figure}[t]
    \centering
    \includegraphics{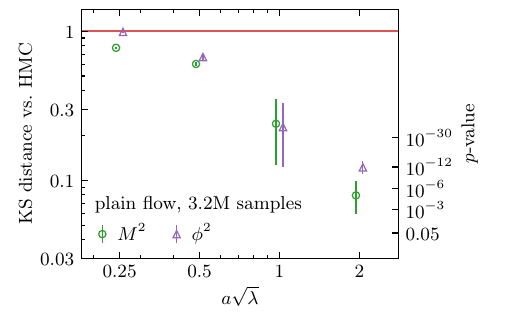}
    \caption{Training critical slowing down of plain flows on the line $g=9$: KS distance
      between flow samples and nearly uncorrelated FA+2SW configurations after 3.2M
      training samples, averaged over the last 10 validations and three seeds. The right
      axis gives the $p$-value of a single test, and the red line the largest possible KS
      distance.}
    \label{fig:csd}
  \end{figure}
  \paragraph*{Normalizing flows.---}
  Given an action $S(\phi)$, a \emph{trivializing} map $F$~\cite{Luscher:2009eq} is an
  invertible and differentiable map such that, if all sites of a field $\chi$ are
  independently distributed according to a trivial density, here $\mathcal{N}(0,1)$, then $\phi=F(\chi)$ is
  distributed according to $p(\phi)$. Ref.~\cite{Albergo:2019eim} proposed to approximate
  such maps with \emph{normalizing flows}~\cite{Rezende:2015ocs}, \ie invertible
  machine-learning models $F_\theta$ with trainable parameters $\theta$, under which
  $\phi=F_\theta(\chi)$ has the model density $q(\phi)$. The flow is trained by
  minimizing the reverse Kullback--Leibler divergence (KLD) $D_{\mathrm{KL}}(q\Vert p)$,
  which only requires samples of $q$ and the action. Expectation values in $p$ are then
  obtained exactly by reweighting samples of $q$ with the \emph{importance weights}
  $w(\phi)=\smash{e^{-S(\phi)}}/q(\phi)$, and the quality of a model is measured by the effective
  sample size $\ESS=\smash{\braket{w}_q^2/\braket{w^2}_q}$, \ie the fraction of statistics left
  after reweighting. If $\log(w)$ is normally distributed under $q$,
  \begin{equation}
    \ESS=e^{-\VLW}\quad\text{with}\quad\VLW=\var_q[\log(w)]\,,\label{eq:essgauss}
  \end{equation}
  where $\VLW$ is the variance of the log-weights, equal in this case to
  $2D_{\mathrm{KL}}(q\Vert p)$.

  The original flow model proposed in Ref.~\cite{Albergo:2019eim} is a composition of
  several \emph{masked affine coupling layers}. One first chooses a subset of lattice
  sites $\Gamma$ and then defines $\chi_\Gamma$ as the field $\chi$ with all sites not in
  $\Gamma$ set to zero. Naturally, $\chi_{\bar\Gamma}=\chi-\chi_\Gamma$, where
  $\bar\Gamma$ is the complement of $\Gamma$. The coupling layer $A_\theta$ is then
  defined with $A_\theta(\chi)_\Gamma=\chi_\Gamma$, and
  \begin{equation}
    A_{\theta}(\chi)_{\bar\Gamma}=e^{s(\chi_\Gamma)}\odot\chi_{\bar\Gamma}+t(\chi_\Gamma)_{\bar\Gamma}\,,
    \label{eq:affine}
  \end{equation}
  where $\odot$ is the elementwise product, $s$ and $t$ are neural networks, and $\theta$
  is the union of their trainable
  parameters. $A_{\theta}$ has a trivial inverse and an analytically known
  Jacobian.
  \begin{figure}[t]
    \centering
    \includegraphics[width=\columnwidth]{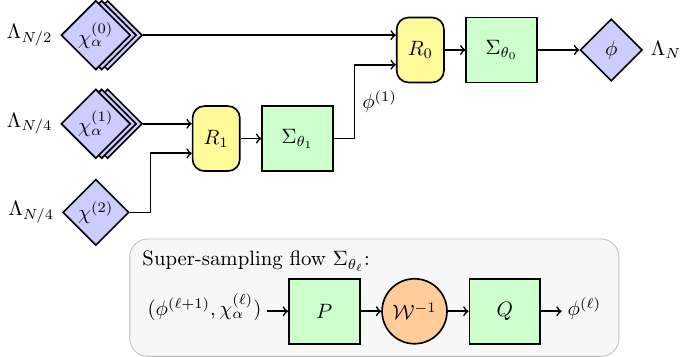}
    \caption{Multiresolution flow with two super-sampling flow (SSF) levels. Diamonds are fields, labeled with
      their lattice. At level $\ell$, the ActNorm layer $R_\ell$ rescales the inputs, and
      the SSF $\smash{\Sigma_{\theta_\ell}}$ (bottom) combines $\phi^{(\ell+1)}$ with the
      latent details $\smash{\chi^{(\ell)}_\alpha}$ into the field $\phi^{(\ell)}$ on a
      lattice twice as fine.}
    \label{fig:mrflow}
  \end{figure}
  \paragraph*{Scalar field theory setup.---}
  In this Letter we consider the $\phi^4$ theory for real scalar fields in two dimensions,
  defined through the lattice action
  \begin{equation}
    S(\phi)=a^2\sum_{x\in\Lambda_N}\biggl\{
      \frac{1}{2}{\textstyle\sum_\nu}[\partial_{\nu}\phi(x)]^2+\frac{m^2}{2}\phi(x)^2
      +\frac{\lambda}{4}\phi(x)^4\biggr\},
  \end{equation}
  where $\Lambda_N$ is the periodic lattice with $N^2$ sites, spacing $a$ and extent $L=Na$,
  and $\partial_{\nu}\phi(x)=a^{-1}[\phi(x+a\hat{\nu})-\phi(x)]$ with $\hat{\nu}$ the unit vector in
  direction $\nu$. In two dimensions, $\phi$ is dimensionless and $\lambda$ has mass
  dimension 2, so the theory is super-renormalizable. One can then define the
  \emph{normal-ordering mass} $\mu^2$ through the equation $\mu^2=m^2+3\lambda\,G(a\mu)$,
  where $G$ is the one-loop lattice tadpole
  \begin{equation}
    G(u)=\frac{2}{\pi(4+u^2)}K\left(\frac{4}{4+u^2}\right)\,,
  \end{equation}
  with $K$ the complete elliptic integral of the first kind, as a function of its modulus.
  Since $\lambda$ needs no renormalization, it sets the physical scale of the theory.
  Lines of constant physics are then defined by keeping the dimensionless coupling
  $g=\lambda/\mu^2$ fixed and taking the continuum limit $\smash{a\sqrt{\lambda}}\to 0$, which
  only requires the mass subtraction above, thanks to the super-renormalizability of the
  theory. In particular, there exists a non-perturbative critical value $g_c$ at which
  the infinite-volume pole mass $m_{\mathrm{pole}}$ of the field vanishes, and therefore
  the correlation length $\xi=1/m_{\mathrm{pole}}$ diverges. For $g>g_c$, the
  $\mathbb{Z}_2$ symmetry $\phi\mapsto-\phi$ is spontaneously broken. In this scheme, lattice Monte Carlo
  simulations~\cite{Bronzin:2018tqz,Durr:2025hfu} and tensor-network
  methods~\cite{Vanhecke:2021noi} give $g_c\simeq11.1$.

  It is natural to build normalizing-flow models that already respect the $\mathbb{Z}_2$
  symmetry of the theory. Therefore, all models in this Letter are built from
  $\mathbb{Z}_2$-equivariant affine coupling layers, defined through \cref{eq:affine} with
  the following constraints: $N_1=(u,t)$ is a pair of neural networks such that
  $N_1(-\chi)=-N_1(\chi)$, and $\smash[t]{s(\chi)=N_2[u(\chi)^2]}$, where $N_2$ is an additional
  arbitrary network. The constraint on $N_1$ can be achieved, for example, by using
  $\tanh$ activations and no biases~\cite{Nicoli:2020njz}, so that
  $A_{\theta}(-\chi)=-A_{\theta}(\chi)$.
  \begin{figure*}[t]
    \centering
    \includegraphics{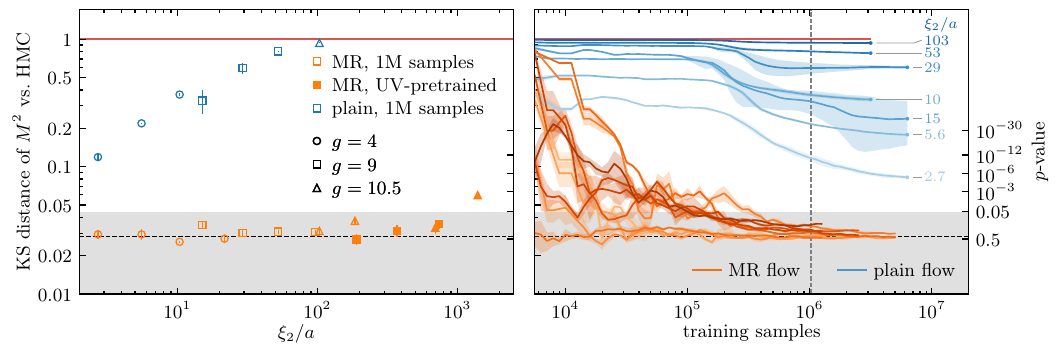}
    \caption{MR and plain flows compared with nearly uncorrelated FA+2SW configurations
      through the KS distance of $M^2$. Left: after 1M training samples for $N\leq256$,
      averaged over the last 10 validations and three seeds, and after training for the
      UV-pretrained MR flows. Right: during training, averaged over validations and seeds;
      colors darken as $\xi_2/a$ grows, and the vertical dashed line marks the budget of
      the left pane. The right axes give, as a guide, the $p$-value of a single test; the
      gray band marks $p>5\%$, the horizontal dashed line the mean distance for an exact
      sampler, and the red line the largest possible KS distance.}
    \label{fig:mr}
  \end{figure*}
  \paragraph*{Training critical slowing down.---}
  We trained plain flows, \ie compositions of the layers above with checkerboard masks,
  on the line $g=9$ for $N=16$ to $128$, so that $\smash{a\sqrt{\lambda}}$ goes from 2 down to
  0.25 in a fixed physical volume $\smash{L\sqrt{\lambda}}=32$. The number of layers grows with
  $N$, from 66 to 128, and each model is trained with three seeds, using AdamW with path
  gradients~\cite{Vaitl:2022}, batches of 256 samples (128 for $N=128$), and a learning
  rate decaying exponentially from $\smash[t]{10^{-3}}$ to $\smash[t]{10^{-4}}$ over 25k steps.
  Since the ESS is estimated from flow samples, it cannot detect regions of the target
  that the model fails to sample~\cite{Nicoli:2023qsl}. We therefore measure the quality
  of each flow at long distances with the Kolmogorov--Smirnov~(KS) distance between 1024 flow samples and 10k HMC configurations, for $M^2$, where
  $M=N^{-2}\sum_{x}\phi(x)$ is the magnetization, and for
  $\phi^2=N^{-2}\sum_{x}\phi(x)^2$. The KS distance is the largest gap
  between the empirical cumulative distributions of an observable in the two samples: it
  is 0 for identical samples and 1 when all flow samples lie on one side of all HMC
  samples. Unlike a comparison of expectation values, it tests the whole distribution of
  the observable. We stress that this distance and the HMC configurations serve only to
  evaluate the algorithms in this Letter: training uses the action alone, through the reverse
  KLD, and never involves HMC data or the KS distance. All models are compared at the
  same budget of 3.2M training samples, \ie halfway through training for $N\leq64$ and
  at its end for $N=128$. \Cref{fig:csd} shows these distances
  as a function of $\smash{a\sqrt{\lambda}}$. On the same line, the Supplemental Material
  gives the integrated autocorrelation time of $M^2$ in HMC for $N=64$ to 512, with and
  without Fourier acceleration~(FA)~\cite{Batrouni:1985jn} or two Swendsen--Wang~(SW)
  cluster updates~\cite{Swendsen:1987ce,Brower:1989mt} per trajectory (2SW). Along this
  line, the second-moment correlation length $\xi_2$, a finite-volume estimate of $\xi$
  measured with HMC, grows from $\xi_2/a=5.2$ to 52.5.

  We observe the expected critical slowing down for the non-accelerated versions of HMC,
  which the SW updates only reduce. Regarding flow training, and consistently with
  Ref.~\cite{DelDebbio:2021qwf}, plain flows are unable to learn long-distance physics.
  From $\smash{a\sqrt{\lambda}}=2$ to 0.25, the KS distance of $M^2$ grows from 0.08 to 0.77, and
  that of $\phi^2$ reaches 0.99, \ie almost its maximum of 1. At the end of training
  (6.4M samples, 3.2M for $N=128$), no model reaches the $5\%$ threshold for the
  magnetization-squared KS $p$-value versus HMC, even at $N=16$. Plain flows therefore
  face the same difficulty as HMC in capturing long-distance physics, which Fourier
  acceleration solves for HMC. A better measure for studying this scaling would be the
  training time needed to reach a fixed quality, but plain flows reach no common threshold
  within our training budget: for $\xi_2/a\geq29$, their KS distance of $M^2$ remains
  above 0.4.
  \paragraph*{Multiresolution normalizing flows.---}
  To address the training critical slowing down described above, we propose a new class of
  normalizing flows that distribute coupling layers across the physical scales of the
  system, so that training remains a bounded problem at each scale. The multiresolution (MR) architecture is
  built on the \emph{discrete wavelet transform} (DWT), which we summarize here (see
  Ref.~\cite{Mallat:2009} for details). In this section, we use lattice units, \ie $a=1$, in $d$ dimensions. Let $f_0$ and $f_1$ be one-dimensional low- and high-pass filters with finite
  support. Writing $\alpha_\nu$ for the binary digits of $\alpha\in\{0,\dots,2^d-1\}$, the
  DWT of $\phi$ is the set of $2^d$ fields on $\Lambda_{N/2}$
  \begin{equation}
    \mathcal{W}\phi_\alpha(x)=\sum_{y\in\Lambda_N}\phi(y)\,f_\alpha(y-2x)\,,\label{eq:dwt}
  \end{equation}
  with $f_\alpha(y)=f_{\alpha_0}(y_0)\cdots f_{\alpha_{d-1}}(y_{d-1})$, \ie a periodic
  filtering with $f_\alpha$ followed by the selection of even sites. The component
  $\mathcal{W}\phi_\alpha$ is low-pass in the directions where $\alpha_\nu=0$ and
  high-pass where $\alpha_\nu=1$. The fully low-pass \emph{approximation} component
  $\mathcal{W}\phi_0$ is a linear block-spin transformation of
  $\phi$~\cite{Kadanoff:1966wm}; for the Haar filter $f_0=(1,1)/\smash{\sqrt{2}}$, it is the average
  of $\phi$ over blocks of $\smash[t]{2^d}$ sites, up to a factor $\smash{2^{d/2}}$. The $2^d-1$
  \emph{detail} components $\mathcal{W}\phi_{\alpha}$ with $\alpha\geq 1$ contain the fluctuations
  removed by this blocking. When $f_0$ is an orthonormal wavelet filter with $n_f$
  coefficients and $f_1$ is its mirror filter
  $f_1(y)=(-1)^y f_0(n_f-1-y)$, the DWT is orthogonal, and its inverse is simply its transpose.
  Applying the DWT recursively to the approximation component produces a hierarchy of
  fields called a \emph{multiresolution analysis} of $\phi$. In a nutshell, the Haar DWT is a renormalization group blocking transformation on blocks of $2^d$ sites, complemented by $2^d-1$ additional coarse lattices necessary to reconstruct the discarded degrees of freedom exactly.

  We now define a \emph{super-sampling flow (SSF)} through the composition
  \begin{equation}
    \Sigma_{\theta}(\chi)=Q_{\theta_{\mathrm{post}}}[\mathcal{W}^{-1}P_{\theta_{\mathrm{pre}}}(\chi)]\,,
  \end{equation}
  where $\theta=(\theta_{\mathrm{pre}},\theta_{\mathrm{post}})$ are trainable parameters, and
  \begin{itemize}
    \item $P$ is the \emph{pre coupling}: a plain flow acting on a vector $\chi_\alpha$ with $2^d$ channels indexed by $\alpha$, which are all $(N/2)^d$ coarse fields, with masking on the channels;
    \item $Q$ is the \emph{post coupling}: a plain flow acting on a single $N^d$ fine field, with checkerboard masking.
  \end{itemize}
  SSFs can then be composed across scales, by feeding the field $\Sigma_{\theta}(\chi)$ on $\Lambda_N$ as the $\alpha=0$ component of another SSF, which returns a field on $\Lambda_{2N}$. Because all latent fields are drawn from $\mathcal{N}(0,1)$, we found that training is faster when each level first rescales its $2^d$ input channels individually, with one trainable factor per channel. This operation $R_\ell$ is the scale-only version of the activation normalization (ActNorm) layer of Ref.~\cite{Kingma:2018gyr}. It lets the model turn the arbitrary unit width of the input noise into the hierarchy of fluctuation amplitudes across the scales of the target theory. The construction above, illustrated in \cref{fig:mrflow}, is a \emph{2-level multiresolution flow}, and is trivial to generalize to an arbitrary number of levels. When $N=2^r$, the model can have a maximum of $r$ levels, in which case the coarsest input $\smash{\chi^{(r)}}$ is a single number.

  \paragraph*{Results, learning the infrared.---}
  We trained the MR architecture of the previous section on the lines $g=4$, 9 and 10.5,
  the last one being close to the critical point. In the fixed physical volume
  $\smash{L\sqrt{\lambda}}=32$, the lattice size goes from $N=32$ to 256, \ie $\smash{a\sqrt{\lambda}}$
  from 1 down to $1/8$, so that $\xi_2/a$ ranges from 2.7 to 186; the full list of
  parameters is given in the Supplemental Material. In all cases, the MR model uses the
  Haar wavelet and the maximal number of levels allowed by $N$, and is trained with three
  seeds, using AdamW with path gradients and a
  learning rate decaying exponentially from $10^{-3}$ to $10^{-4}$ over 20k
  steps, 30 times larger for the ActNorm layers. Additional runs at $N=128$ showed that longer Daubechies and Coiflet
  filters~\cite{Mallat:2009} train worse than Haar. The plain
  flows of the previous section, extended to the three lines, have the same number of
  parameters as the MR models within about 1\%. After 1M training samples, the KS
  distance of $M^2$ of the MR flows lies between 0.026 and 0.038 for all $\xi_2/a$ from
  2.7 to 186, at most 0.01 above the mean distance 0.028 of an exact sampler, whereas that
  of the plain flows grows from 0.12 to 0.94 with $\xi_2/a$ (\cref{fig:mr}). The KS distance
  of every MR flow also falls below 0.06, and remains there, after at most 300k
  training samples, with no systematic dependence on $\xi_2/a$, while no plain flow of
  \cref{fig:mr} ever reaches this threshold. The KS distances of the wavelet details
  at the three coarsest levels also fall below 0.06 within 400k samples, whereas the
  plain flows fail at every level (see the Supplemental Material).
  \paragraph*{Scaling, UV pretraining.---} Although MR flows learn the infrared dynamics
  of the theory equally well at all correlation lengths for a fixed budget, their ESS at a
  given training cost drops quickly beyond $N\simeq256$. This is a non-critical
  ultraviolet (UV) effect, and the following rough model guided our training strategy.
  Let us assume that, up to a constant, $\log(q)$ differs from $-S$ by a sum
  $\smash{\sum_x}E(x)$ of local terms, which describe the errors of the model at the lattice
  scale. Then
  $\log(w)=-\smash{\sum_x}E(x)$ up to a constant, and translational invariance gives
  \begin{equation}
    \VLW=N^d\epsilon_{\mathrm{UV}}\quad\text{with}\quad
    \epsilon_{\mathrm{UV}}=\sum_x\cov_q[E(x),E(0)]\,.
  \end{equation}
  As a sum of many weakly correlated terms, $\log(w)$ is close to Gaussian, and
  \cref{eq:essgauss} gives $\smash[t]{\ESS\simeq\exp(-N^d\epsilon_{\mathrm{UV}})}$. Similar arguments
  were made for growing volumes at a fixed lattice spacing, where subvolumes larger than
  the correlation length decorrelate~\cite{Finkenrath:2022ogg,Komijani:2023fzy,
  Abbott:2022zsh}, and Ref.~\cite{Abbott:2022zsh} noted that they do not constrain the
  continuum limit at fixed $L/\xi$. Here, however, the errors on the short-distance
  physics are correlated over a few lattice spacings only, so that
  $\epsilon_{\mathrm{UV}}$ should depend little on $\xi/a$, and the ESS decays
  exponentially with $\smash[t]{N^d}$ also when the lattice spacing goes to zero at fixed physical
  volume.

  Two properties of our MR model allow us to reduce $\epsilon_{\mathrm{UV}}$ cheaply.
  First, the levels separate the scales, so that most of the UV error sits in the finest
  levels. Second, all layers are convolutional and apply to lattices of any size. We
  therefore train a source model at $N=64$ with the bare couplings of the target volume, up to an ESS above
  0.99. The target model then copies the three finest levels of the source to its own
  finest levels, and is trained as a whole at size $N$. We call this procedure \emph{UV
  pretraining}. In preliminary runs at $N=1024$ on the line $g=9$, it raised the ESS from
  0.05 to about 0.25 at an equal cost of about 8 GPU hours. UV pretraining gives models
  usable for sampling down to $\smash{a\sqrt{\lambda}}=0.0156$, an order of magnitude finer than
  in the previous section, still in the physical volume $\smash{L\sqrt{\lambda}}=32$. These
  $N=2048$ models reach an ESS of 17--19\% on the lines $g=9$ and 10.5, after
  20M training samples for the source and 40k at $N=2048$. On the
  line $g=10.5$, the correlation length is $\xi_2/a=1400(20)$, and extrapolating the
  plain HMC fit of the Supplemental Material, obtained on the line $g=9$, to this lattice
  spacing
  gives $\tau_{\mathrm{int}}(M^2)$ of a few
  hundred thousand trajectories. In comparison, our model used as the proposal of an
  independence Metropolis chain has $\tau_{\mathrm{int}}(M^2)=6.6(5)$ proposals. The KS distances
  of these UV-pretrained models in \cref{fig:mr} lie in the gray band, except at $g=10.5$ and $N=2048$, where the distance is 0.060(3). The raw
  samples of this model therefore have a small bias in $M^2$, which reweighting or the Metropolis step removes,
  at a cost set by the ESS of 17\%. Its reweighted correlation length is
  $\xi_2/a=1431(36)$, in agreement with HMC.
  \paragraph*{Discussion and conclusion.---} We observe, in agreement with
  Ref.~\cite{DelDebbio:2021qwf}, that the training of the original normalizing flow
  architecture of Ref.~\cite{Albergo:2019eim} suffers from a phenomenon very similar to
  the critical slowing down of local and hybrid MC updates.
  Rebuilding the same simple model scale by scale with the inverse wavelet transform
  solves this problem efficiently. The
  resulting multiresolution flows reach the same quality for the same number of training
  samples at all correlation lengths from $\xi_2/a=2.7$ to 186. On large lattices, \ie
  $N\geq512$, the extensive nature of the UV errors causes an additional, non-critical
  slowing down of training, and we showed that pretraining the finest levels
  in a small physical volume overcomes it, with usable samplers up to $\xi_2/a=1400$.

  Generative models built on a similar scale decomposition were studied before, in
  machine learning~\cite{Dinh:2016pgf,Hu:2020fbc,Yu:2020wfl,Guth:2022wsg} and in
  statistical and lattice field theory~\cite{Li:2018ihr,Bachtis:2021eww,Bialas:2022qbs,
  Marchand:2022fxp,Lempereur:2024hfe,Abbott:2024knk,Bauer:2024byr,Singha:2026slc,
  Merali:2026osa,Cellini:2026yqc}. With a similar wavelet decomposition,
  Refs.~\cite{Marchand:2022fxp,Lempereur:2024hfe} address a different problem, the
  estimation of an unknown energy from samples, which they achieve without critical
  slowing down. Here, the action is known, and MR flows learn to sample its distribution
  from the action alone. The closest to ours is the multilevel sampler of Ref.~\cite{Singha:2026slc}, whose
  super-sampling step is very similar in purpose to the inverse DWT. However, it relies on
  more complex continuous flows, and most of the models above are strictly conditional,
  \ie the layers of a finer level cannot modify the distribution of the coarser
  components of the field. Our MR model is instead built from standard discrete coupling
  layers, and its post couplings can modify the density of the whole field up to their
  level. Using the code and models released with
  Ref.~\cite{Singha:2026slc}, we compared both samplers at their benchmark point
  ($\smash{a\sqrt{\lambda}}=0.55$, $g\simeq9.7$) for equal numbers of training samples: they
  perform similarly at $N=64$, whereas at $N=256$ MR flows reach an ESS about 4 times
  higher. The Supplemental Material details this comparison, including the models of
  Refs.~\cite{Bauer:2024byr,Gerdes:2022eve}.

  In conclusion, the training of multiresolution flows at a fixed budget shows no
  critical slowing down in two-dimensional $\phi^4$ theory, and these flows, with reweighting,
  give exact results in regimes where the correlation length reaches a thousand lattice
  spacings. This result should be viewed as a proof of concept towards
  more general multiresolution architectures, since Fourier acceleration and cluster
  updates already largely solve this problem for this theory. The longer-term target of
  our program is Yang--Mills theory, and our main motivation for the wavelet transform is
  its sparse and local nature, which lowers the mathematical and numerical barriers to a
  generalization to gauge fields. For gauge-covariant matter fields, the DWT generalizes
  easily by using parallel transport in the convolutions, as recently and independently
  observed in Ref.~\cite{Chakraborty:2026xbv}. The gauge connection itself is a more
  challenging problem, on which we are currently working.
  \begin{acknowledgments}
    \paragraph*{Acknowledgments.---} AP would like to warmly thank Elia Cellini, Tej
    Kanwar, and Satria Widyanto for useful discussions. AP is supported in part by UK
    STFC grant ST/X000494/1. This work used the DiRAC Extreme Scaling service Tursa at the
    University of Edinburgh, managed by the
    EPCC on behalf of the STFC DiRAC HPC Facility (www.dirac.ac.uk). The DiRAC service at
    Edinburgh was funded by BEIS, UKRI and STFC capital funding and STFC operations
    grants. DiRAC is part of the UKRI Digital Research Infrastructure.
  \end{acknowledgments}
  \paragraph*{AI use disclosure.---} The concept of multiresolution flows and their
  construction from wavelets are entirely the author's, and were developed without AI
  assistance; the author also wrote most of the software and of the manuscript without
  it. The AI assistants Claude Code (Opus 5.5, Anthropic) and Codex
  (GPT 6.3 Astra, OpenAI) were used in the final stages of this project for code
  optimization for NVIDIA GPUs, code review, training job automation, figure production, manuscript review
  and literature discovery. The author directed these tasks and verified all outputs.
  %
%
%
%
%
%
%
%
%
%
 %

\clearpage
\makeatletter\global\let\@FMN@list\@empty\makeatother
\setcounter{dbltopnumber}{2}
\setcounter{secnumdepth}{3}
\renewcommand{\theequation}{S\arabic{equation}}
\renewcommand{\thefigure}{S\arabic{figure}}
\renewcommand{\thetable}{S\arabic{table}}
\renewcommand{\thesection}{S\Roman{section}}
\renewcommand{\citenumfont}[1]{S#1}
\renewcommand{\bibnumfmt}[1]{[S#1]}
\setcounter{section}{0}
\setcounter{equation}{0}
\setcounter{figure}{0}
\setcounter{table}{0}
\renewcommand{\theHsection}{S\arabic{section}}
\renewcommand{\theHequation}{S\arabic{equation}}
\renewcommand{\theHfigure}{S\arabic{figure}}
\renewcommand{\theHtable}{S\arabic{table}}
\onecolumngrid\begin{center}\large\bfseries Supplemental Material for:\\
    Multiresolution normalizing flows and training critical slowing down\end{center}\vspace{\baselineskip}\twocolumngrid
  \section{Hybrid Monte Carlo simulations}
  \label{S-sec:hmc}
  All Monte Carlo ensembles of this work not based on a flow model are generated with the HMC
  algorithm~\cite{S-Duane:1987de}, using trajectories of unit length integrated with the
  second-order Omelyan scheme~\cite{S-Omelyan:2002qkh}. With Fourier acceleration~(FA)~\cite{S-Batrouni:1985jn}, the molecular dynamics is preconditioned with the free
  lattice propagator $\smash[t]{(-\Delta+m_{\mathrm{FA}}^2)^{-1}}$, where $\Delta$ is the lattice
  Laplacian. The Swendsen--Wang (SW) updates are the embedded Ising cluster updates of
  Ref.~\cite{S-Brower:1989mt}, with two sweeps after each trajectory. The measured
  correlation length is the second-moment one,
  \begin{equation}
    \frac{\xi_2}{a}=\frac{1}{2\sin(\pi/N)}
    \sqrt{\frac{\langle\hat C(0)\rangle}{\langle\hat C(p_1)\rangle}-1}\,,
  \end{equation}
  where $\hat C(0)=N^2M^2$ and $\hat C(p_1)$ is the power of the field at the lowest
  nonzero momentum $2\pi/(Na)$, averaged over both directions.

\begin{figure}
    \centering
    \includegraphics{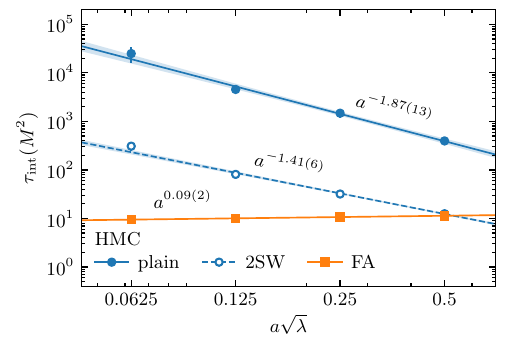}
    \caption{Critical slowing down of HMC towards the continuum limit on the line $g=9$:
      integrated autocorrelation time of $M^2$, in trajectories, against the lattice
      spacing $\smash{a\sqrt{\lambda}}$, for plain HMC, HMC with two SW sweeps per
      trajectory (2SW) and HMC with FA, with power-law fits in $a$ and their error bands.}
    \label{S-fig:hmc}
  \end{figure}

  \Cref{S-tab:hmc} lists the runs on the line $g=9$ behind \cref{S-fig:hmc} and
  \cref{fig:csd}. Those used for the integrated autocorrelation times of
  \cref{S-fig:hmc} start from a configuration equilibrated with 2000
  trajectories of FA+2SW, use 8 integration steps per trajectory and measure the
  observables after every trajectory; the acceptance rate is between 0.97 and 0.99. The
  FA mass is set to $m_{\mathrm{FA}}=1/\xi_2$, with $\xi_2$ taken from the reference
  ensemble of each point described below, which uses a fixed FA mass. The integrated
  autocorrelation time is estimated with the automatic window $W\geq6\tau_{\mathrm{int}}$ of Ref.~\cite{S-Madras:1988ei}, with
  the error $\tau_{\mathrm{int}}\smash{\sqrt{2(2W+1)/n}}$ for a run of $n$ trajectories.
  \Cref{S-fig:hmc} shows these autocorrelation times with power-law fits in $a$: plain HMC
  slows down like $\smash[t]{a^{-1.87(13)}}$, the 2SW updates only reduce the exponent to
  $-1.41(6)$, and FA removes the slowing down.

  The reference ensembles, used for the Kolmogorov--Smirnov tests and the measurement of
  $\xi_2$, are generated with FA+2SW at the fixed mass $a^2m_{\mathrm{FA}}^2=0.01$ and 8
  integration steps per trajectory (32 at $N=16$), with 1000 thermalization
  trajectories followed by 20,000 trajectories measured every other trajectory.
  Their autocorrelation times, estimated in the same way, are given in \cref{S-tab:hmc}.
  In the ensembles used for the Kolmogorov--Smirnov tests of \cref{fig:csd}
  ($N\leq128$), the integrated
  autocorrelation times of $\smash[t]{M^2}$ and $\smash[t]{\phi^2}$ are at most 1.3 measurements, so that
  their 10k configurations are close to independent.

  On the lines of constant physics, the MR and the plain flows trained from scratch have
  separate reference ensembles, generated with the same parameters. These
  20,000-trajectory ensembles are the references of all KS tests up to $N=512$. At
  $N=512$, where such an ensemble is the reference of the UV-pretrained flow of
  \cref{fig:mr}, the integrated autocorrelation time of $M^2$ reaches 4.8
  measurements, so that its effective size is about 1000. At
  $N\geq1024$ and for the UV-pretrained flows in physical volumes other than
  $\smash{L\sqrt{\lambda}}=32$, the reference instead combines four independent chains of
  $1.2\times10^5$ trajectories each, which also give $\xi_2$ at $N=256$ on the lines $g=9$
  and 10.5. The first $2\times10^4$ trajectories of each chain are for thermalization,
  and the following ones are measured every 20 trajectories; keeping every other
  measurement of the four chains gives 10k configurations, 40 trajectories
  apart. These chains use FA with $a^2m_{\mathrm{FA}}^2=0.01$, except at $N=2048$,
  where $\smash[t]{a^2m_{\mathrm{FA}}^2=(0.37N)^{-2}}$, close to $\smash[t]{(a/\xi_2)^2}$. In units of these
  configurations, the integrated autocorrelation times of $M^2$ and $\phi^2$ are at most
  1.3, reached at $N=1024$ on the line $g=10.5$, so that the effective size of these
  references is about 4000 or more.
  \begin{table*}
    \begin{ruledtabular}
      \begin{tabular}{rllllrr}
        $N$ & $a^2\lambda$ & $a^2m^2$ & $\xi_2/a$ & algorithm & trajectories
        & $\tau_{\mathrm{int}}(M^2)$\\
        \colrule
        16  & 4          & $-3.48$  & $5.19(5)$    & FA+2SW & 20,000 & $1.571(74)$\\
        32  & 1          & $-1.23$  & $15.1(2)$  & FA+2SW & 20,000 & $2.06(11)$\\
        64  & 0.25       & $-0.392$ & $29.3(3)$  & FA+2SW & 20,000 & $2.11(12)$\\
        64  & 0.25       & $-0.392$ & $29.3(3)$  & plain  & 500,000 & $396(55)$\\
        64  & 0.25       & $-0.392$ & $29.3(3)$  & 2SW    & 200,000 & $12.52(49)$\\
        64  & 0.25       & $-0.392$ & $29.3(3)$  & FA     & 200,000 & $11.30(42)$\\
        128 & 0.0625     & $-0.119$ & $52.5(7)$  & FA+2SW & 20,000 & $2.45(14)$\\
        128 & 0.0625     & $-0.119$ & $52.5(7)$  & plain  & 1,000,000 & $1470(280)$\\
        128 & 0.0625     & $-0.119$ & $52.5(7)$  & 2SW    & 200,000 & $31.9(2.0)$\\
        128 & 0.0625     & $-0.119$ & $52.5(7)$  & FA     & 200,000 & $10.80(39)$\\
        256 & 0.0156     & $-0.0349$ & $97.0(6)$ & FA+2SW & 20,000 & $3.95(28)$\\
        256 & 0.0156     & $-0.0349$ & $97.0(6)$ & plain  & 3,000,000 & $4550(870)$\\
        256 & 0.0156     & $-0.0349$ & $97.0(6)$ & 2SW    & 200,000 & $81.0(8.0)$\\
        256 & 0.0156     & $-0.0349$ & $97.0(6)$ & FA     & 200,000 & $10.08(35)$\\
        512 & 0.00391    & $-0.0100$ & $191(4)$ & FA+2SW & 20,000 & $9.6(1.0)$\\
        512 & 0.00391    & $-0.0100$ & $191(4)$ & plain  & 5,000,000 & $24900(8600)$\\
        512 & 0.00391    & $-0.0100$ & $191(4)$ & 2SW    & 200,000 & $309(59)$\\
        512 & 0.00391    & $-0.0100$ & $191(4)$ & FA     & 200,000 & $9.44(32)$\\
      \end{tabular}
    \end{ruledtabular}
    \caption{HMC runs on the line $g=9$ used in \cref{S-fig:hmc} and \cref{fig:csd},
      with the integrated
      autocorrelation time of $M^2$ in trajectories. The algorithm is plain HMC, HMC with
      Fourier acceleration (FA), with two SW sweeps per trajectory (2SW), or with both.
      The FA+2SW runs are the reference ensembles, with 10k configurations each, used
      for the Kolmogorov--Smirnov tests of \cref{fig:csd} ($N\leq128$) and of the
      UV-pretrained flow of \cref{fig:mr} at $N=512$, and for the measurement of
      $\xi_2/a$; at $N=128$, $\xi_2/a$ comes from a second FA+2SW run with
      the same parameters, and at $N=256$ from the four long FA+2SW chains described in
      the text.}
    \label{S-tab:hmc}
  \end{table*}

  \section{Multiresolution flow training}
  \label{S-sec:mr}
  This section describes the MR flows, trained from scratch or UV-pretrained, and the
  plain flows; \cref{S-tab:plain,S-tab:mr} list their parameters. All flows are built from
  the $\mathbb{Z}_2$-equivariant affine coupling layers of the Letter, with periodic
  convolutions, and the MR flows use the Haar wavelet. In each coupling layer, $N_1$ has
  one hidden layer of 16 channels and no biases, with a $\tanh$ after each of its two
  convolutions, and $N_2$ is a single convolution followed by a $\tanh$.
  Ref.~\cite{S-DelDebbio:2021qwf} instead takes $s$ as the absolute value of an odd
  network; our choice keeps $s$ smooth, provided $N_1$ and $N_2$ are, and lets it take
  either sign. The post couplings $Q$ and the plain flows use
  checkerboard masks and kernels of size 5. The pre couplings $P$ act on the $2^d=4$
  wavelet components with kernels of size 3. In each of these layers, the approximation
  component $\alpha=0$ is frozen and only enters the networks, while the three detail
  components are split into a frozen and an updated set; successive layers cycle through
  the six possible splits. For $N=2^r$, the MR flow has $r$ levels, the SSF of level
  $\ell=0,\dots,r-1$ mapping $\smash{\phi^{(\ell+1)}}$ on $\smash{\Lambda_{N/2^{\ell+1}}}$
  to $\smash{\phi^{(\ell)}}$ on $\smash{\Lambda_{N/2^{\ell}}}$, so that $\ell=0$ is the finest level. For
  the flows trained from scratch, the numbers of pre and post couplings at level $\ell$
  are
  \begin{equation}
    (n_P,n_Q)_\ell=\begin{cases}
      (7,16) & \ell\leq r-4\,,\\
      (14,4) & \ell=r-3\,,\\
      (21,2) & \ell\geq r-2\,.
    \end{cases}
  \end{equation}
  This layout was tuned in preliminary runs at $N=32$, and larger lattices repeat its
  finest level. The plain flows are those of \cref{fig:csd}, extended to the lines
  $g=4$ and 10.5, with 88, 108 and 128 layers at $N=32$, 64 and 128, so that the plain and MR flows differ in their number of
  trainable parameters by at most 1.1\% (\cref{S-tab:plain,S-tab:mr}).

  All flows are trained in IEEE single precision (FP32), using AdamW with a weight decay
  of $\smash[t]{10^{-2}}$ and path gradients for the reverse KLD. The ActNorm log-scales use a
  learning rate 30 times larger than the rest of their level. The flows trained from
  scratch use three seeds each. Their learning rate starts at $10^{-3}$ and decays
  exponentially to $10^{-4}$ at the end of training, \ie after 20k steps for MR
  flows and 25k for plain flows. The batch size is 256 for $N\leq64$, 128 for
  $N=128$ and 64 for $N=256$. All convolution weights and ActNorm log-scales are
  initialized uniformly in $[-10^{-2},10^{-2}]$, and the biases with a normal distribution
  of width $\smash[t]{10^{-2}}$, so the whole MR model starts close to white noise inserted at each
  wavelet scale.

  A UV-pretrained flow is built in two steps. First, a \emph{UV source} with $N=64$ is
  trained at the bare couplings of the target, \ie at the same lattice spacing in a
  physical volume $N/64$ times smaller. The sources have 28 pre and 64 post couplings on
  each of their three finest levels, and are trained for 80k steps with
  batches of 256, a learning rate decaying from $10^{-3}$ to $2\times10^{-5}$, and the
  gradient norm clipped at three times its running average. The target flow then copies
  the three finest levels of its source, while its coarser levels start from the
  initialization above; since the convolutions are periodic and ActNorm has one factor
  per component, the copied weights apply unchanged on the larger lattice. Training
  continues in two phases: 2k steps with the copied levels frozen and a
  learning rate decaying from $2\times10^{-3}$ to $6.7\times10^{-4}$, then 8k
  steps with all levels trained, at learning rates decaying by a factor 25 from
  $5\times10^{-5}$ on the copied levels and $5\times10^{-4}$ on the others. Both phases
  use batches of 16, or 4 at $N=2048$, and run on four NVIDIA A100-80 GPUs with data parallelism at
  $N=1024$ and 2048; all other trainings use a single GPU. The same sources
  also give flows in physical volumes from 4 to 64, at the lattice spacings of $N=256$
  and 1024 on the lines of constant physics. All UV-pretrained flows and their sources use
  a single seed, except the $g=9$ source at $\smash{a\sqrt{\lambda}}=0.0313$ and its
  $N=1024$ target, which use two. With the 8192 evaluation samples of \cref{S-tab:mr}, the
  reweighted $\xi_2$ of the UV-pretrained flows of \cref{fig:mr} agrees with its
  HMC reference within one standard deviation, \eg $\xi_2/a=749(15)$ and 1431(36) at
  $N=2048$ on the lines $g=9$ and 10.5, against 738(5) and 1400(20), while the
  unreweighted flow samples give 766 and 1515. For these two models, the independence
  Metropolis chains of the Letter run over 32k proposals, with acceptance rates of
  0.36 and 0.34, and $\tau_{\mathrm{int}}(M^2)=3.7(2)$ and 6.6(5) proposals, estimated as
  in \cref{S-sec:hmc}.

  Every 20 steps, the flows trained from scratch are validated on 1024 independent
  samples, from which we compute
  the KS distance of $M^2$ and $\phi^2$ to the HMC reference ensemble with the same
  parameters. These reference ensembles have 10k configurations and are generated with
  FA+2SW as described in \cref{S-sec:hmc}, including at $g=4$ and 10.5. The integrated
  autocorrelation times of $M^2$ and $\phi^2$ in these ensembles are at most 1.6
  measurements for $N\leq128$ and reach 2.9 at $N=256$ on the line $g=10.5$, so that the
  effective size of the reference ensembles stays above 1700, larger than the 1024 flow
  samples. For these sample sizes, and treating the configurations as independent, the
  critical KS distance of a single test at the 5\% level is 0.044,
  which bounds the gray band of \cref{fig:mr}, and the mean distance between two
  independent samples of the same distribution is 0.028, which gives its dashed line. The left pane of \cref{fig:mr}
  compares the flows after 1.024M training samples, \ie 4k, 8k and 16k
  steps for batches of 256, 128 and 64, averaging the last 10 validations before this
  budget. We also trained all models at $N=16$ and with an initial learning rate of
  $5\times10^{-4}$; these runs are not used in \cref{fig:mr}.

  \begin{figure}[t]
    \centering
    \includegraphics{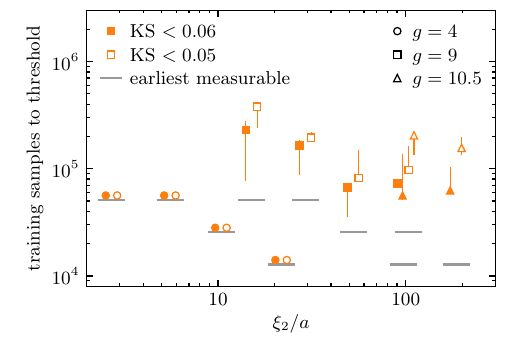}
    \caption{Training cost of the MR flows of \cref{fig:mr} at fixed quality: number
      of training samples after which the mean of 10 consecutive validations of the KS
      distance of $M^2$ stays below 0.06 (filled) or 0.05 (open) until the end of
      training, median over the three seeds with bars from the smallest to the largest
      seed. Gray ticks mark the earliest measurable value of each point, 200 steps times
      the batch size. No plain flow with $N\geq32$ reaches these thresholds.}
    \label{S-fig:cost}
  \end{figure}
  As a training cost at fixed quality, we take the first step after which the mean of 10
  consecutive validations of the KS distance of $M^2$ stays below a threshold until the
  end of training. \Cref{S-fig:cost} shows it for the MR flows of \cref{fig:mr}. With
  the threshold 0.06, it lies between 200 steps, the earliest possible value, and 1620
  steps, \ie between 14k and 280k training samples, a number without systematic
  dependence on $\xi_2/a$, and with the threshold 0.05 it stays below 400k samples. No
  plain flow with $N\geq32$ reaches 0.06, and for $\xi_2/a\geq29$ their mean KS
  distance remains above 0.4. At the budget of \cref{fig:mr}, the KS
  distance of $\smash[t]{\phi^2}$ lies between 0.034 and 0.052 for the MR flows, against 0.31 to
  1.00 for the plain flows. At the end of training, the unreweighted $\xi_2$ of the MR
  flows, from the 8192 evaluation samples of \cref{S-tab:mr}, is within 5\% of its HMC
  value at every point, while that of the plain flows is 7 to 94\% too small, and their
  ESS is below 0.01.

  \begin{figure*}
    \centering
    \includegraphics{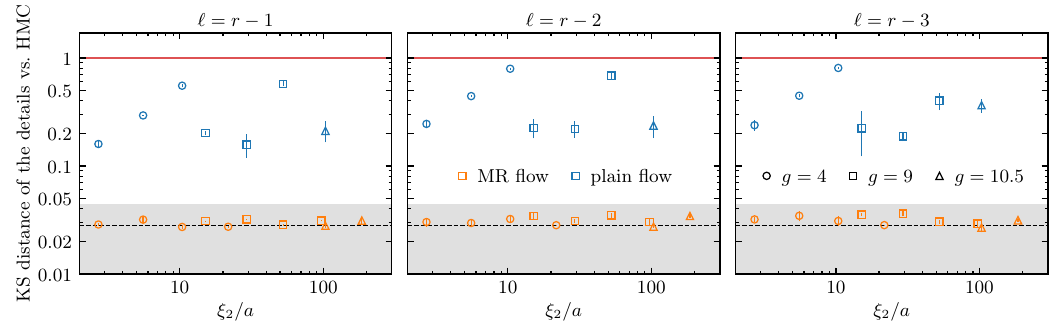}
    \caption{KS distance between flow and HMC samples of the wavelet detail power at the
      levels $\ell=r-1$, $r-2$ and $r-3$ of an $N=2^r$ lattice, for the MR flows (Haar
      wavelet) and the plain flows (Daubechies-2 wavelet) trained from scratch, after
      1.024M training samples, averaged over
      the last 10 validations and over three training seeds, with the standard error
      across seeds. As in \cref{fig:mr}, the gray band marks the $p$-values above
      5\% of a single test, the dashed line the mean distance for an exact sampler, and
      the red line the largest possible KS distance.}
    \label{S-fig:wavelet}
  \end{figure*}
  Each validation also compares with HMC the power of the wavelet details at every level
  of the multiresolution analysis of the field, \ie
  $\sum_{\alpha\geq1}\|\mathcal{W}\phi^{(\ell)}_\alpha(x)\|^2$ with
  $\phi^{(0)}=\phi$ and $\phi^{(\ell+1)}=\mathcal{W}\phi^{(\ell)}_0$, using the Haar
  wavelet for the MR flows and, a setting inherited from early runs, the Daubechies-2
  wavelet for the plain flows. Both wavelets separate the same scales, and on HMC fields
  their detail powers at the three coarsest levels have similar distributions, with means
  within 20\%. \Cref{S-fig:wavelet}
  shows its KS distance at the three coarsest levels, which hold the field fluctuations at the
  scales $L$, $L/2$ and $L/4$, for the flows of the left pane of \cref{fig:mr}.
  It lies between 0.027 and 0.036 for the MR flows at all $\xi_2/a$, against 0.16 to 0.81
  for the plain flows. With the criterion above, the KS distances of the MR flows stay
  below 0.06 at all three levels after at most 380k training samples.
  \begin{table*}[p]
    \renewcommand{\arraystretch}{0.95}
    \begin{ruledtabular}
      \begin{tabular}{rrllrrrrrr}
        $g$ & $N$ & $a\sqrt{\lambda}$ & $a^2m^2$ & $\xi_2/a$ & batch & samples & GPU h
        & layers & par.\\
        \colrule
        4 & 32 & 1 & $-0.881$ & $2.7(1)$ & 256 & 6.4M & 0.83 & 88 & 108k\\
        4 & 64 & 0.5 & $-0.307$ & $5.6(3)$ & 256 & 6.4M & 3.3 & 108 & 132k\\
        4 & 128 & 0.25 & $-0.0979$ & $10.4(3)$ & 128 & 3.2M & 7.8 & 128 & 157k\\
        9 & 32 & 1 & $-1.23$ & $15.1(2)$ & 256 & 6.4M & 0.87 & 88 & 108k\\
        9 & 64 & 0.5 & $-0.392$ & $29.3(3)$ & 256 & 6.4M & 3.4 & 108 & 132k\\
        9 & 128 & 0.25 & $-0.119$ & $52.5(7)$ & 128 & 3.2M & 7.8 & 128 & 157k\\
        10.5 & 128 & 0.25 & $-0.122$ & $103(1)$ & 128 & 3.2M & 7.8 & 128 & 157k\\
      \end{tabular}
    \end{ruledtabular}
    \caption{Plain flows of \cref{fig:mr}, in the physical volume
      $\smash{L\sqrt{\lambda}}=32$: coupling point, reference value of $\xi_2/a$ from HMC,
      training batch size, number of training samples, GPU hours on one NVIDIA A100-80
      GPU, number of checkerboard coupling layers and number of trainable parameters. No
      plain flow was trained at $N=256$.}
    \label{S-tab:plain}
    \vspace{2ex}
    \begin{ruledtabular}
      \begin{tabular}{rrrllrrrrllrl}
        $g$ & $N$ & $L\sqrt{\lambda}$ & $a\sqrt{\lambda}$ & $a^2m^2$ & $\xi_2/a$ & batch
        & samples & GPU h & $n_P$ & $n_Q$ & par. & ESS\\
        \colrule
        \multicolumn{13}{l}{\rule{0pt}{2.5ex}\emph{Trained from scratch}}\\
        4 & 16 & 32 & 2 & $-2.05$ & $1.30(5)$ & 256 & 5.1M & 0.25
        & $7,14,2{\times}21$
        & $16,4,2{\times}2$ & 81k & 0.960\\
        9 & 16 & 32 & 2 & $-3.48$ & $5.19(5)$ & 256 & 5.1M & 0.25
        & $7,14,2{\times}21$
        & $16,4,2{\times}2$ & 81k & 0.871\\
        10.5 & 16 & 32 & 2 & $-3.70$ & $9.32(9)$ & 256 & 5.1M & 0.26
        & $7,14,2{\times}21$
        & $16,4,2{\times}2$ & 81k & 0.759\\
        4 & 32 & 32 & 1 & $-0.881$ & $2.7(1)$ & 256 & 5.1M & 0.38
        & $2{\times}7,14,2{\times}21$
        & $2{\times}16,4,2{\times}2$ & 107k & 0.896\\
        9 & 32 & 32 & 1 & $-1.23$ & $15.1(2)$ & 256 & 5.1M & 0.38
        & $2{\times}7,14,2{\times}21$
        & $2{\times}16,4,2{\times}2$ & 107k & 0.792\\
        4 & 64 & 32 & 0.5 & $-0.307$ & $5.6(3)$ & 256 & 5.1M & 0.80
        & $3{\times}7,14,2{\times}21$
        & $3{\times}16,4,2{\times}2$ & 132k & 0.907\\
        9 & 64 & 32 & 0.5 & $-0.392$ & $29.3(3)$ & 256 & 5.1M & 0.79
        & $3{\times}7,14,2{\times}21$
        & $3{\times}16,4,2{\times}2$ & 132k & 0.834\\
        4 & 128 & 32 & 0.25 & $-0.0979$ & $10.4(3)$ & 128 & 2.6M & 1.4
        & $4{\times}7,14,2{\times}21$
        & $4{\times}16,4,2{\times}2$ & 158k & 0.881\\
        9 & 128 & 32 & 0.25 & $-0.119$ & $52.5(7)$ & 128 & 2.6M & 1.4
        & $4{\times}7,14,2{\times}21$
        & $4{\times}16,4,2{\times}2$ & 158k & 0.811\\
        10.5 & 128 & 32 & 0.25 & $-0.122$ & $103(1)$ & 128 & 2.6M & 1.4
        & $4{\times}7,14,2{\times}21$
        & $4{\times}16,4,2{\times}2$ & 158k & 0.787\\
        4 & 256 & 32 & 0.125 & $-0.0297$ & $21.7(7)$ & 64 & 1.3M & 2.7
        & $5{\times}7,14,2{\times}21$
        & $5{\times}16,4,2{\times}2$ & 183k & 0.767\\
        9 & 256 & 32 & 0.125 & $-0.0349$ & $97.0(6)$ & 64 & 1.3M & 2.7
        & $5{\times}7,14,2{\times}21$
        & $5{\times}16,4,2{\times}2$ & 183k & 0.702\\
        10.5 & 256 & 32 & 0.125 & $-0.0357$ & $186(1)$ & 64 & 1.3M & 2.7
        & $5{\times}7,14,2{\times}21$
        & $5{\times}16,4,2{\times}2$ & 183k & 0.660\\
        \colrule
        \multicolumn{13}{l}{\rule{0pt}{2.5ex}\emph{UV sources}}\\
        9 & 64 & 8 & 0.125 & $-0.0349$ & $43.0(5)$ & 256 & 20M & 9.2
        & $3{\times}28,14,2{\times}21$
        & $3{\times}64,4,2{\times}2$ & 360k & 0.995\\
        9 & 64 & 4 & 0.0625 & $-0.0100$ & $48.2(5)$ & 256 & 20M & 9.2
        & $3{\times}28,14,2{\times}21$
        & $3{\times}64,4,2{\times}2$ & 360k & 0.998\\
        9 & 64 & 2 & 0.0313 & $-0.00283$ & $55.7(8)$ & 256 & 20M & 9.2
        & $3{\times}28,14,2{\times}21$
        & $3{\times}64,4,2{\times}2$ & 360k & 0.998\\
        9 & 64 & 1 & 0.0156 & $-0.000788$ & $69(2)$ & 256 & 20M & 9.2
        & $3{\times}28,14,2{\times}21$
        & $3{\times}64,4,2{\times}2$ & 360k & 0.999\\
        10.5 & 64 & 8 & 0.125 & $-0.0357$ & $49.7(5)$ & 256 & 20M & 9.2
        & $3{\times}28,14,2{\times}21$
        & $3{\times}64,4,2{\times}2$ & 360k & 0.995\\
        10.5 & 64 & 4 & 0.0625 & $-0.0102$ & $52.4(5)$ & 256 & 20M & 9.2
        & $3{\times}28,14,2{\times}21$
        & $3{\times}64,4,2{\times}2$ & 360k & 0.998\\
        10.5 & 64 & 2 & 0.0313 & $-0.00288$ & $57(1)$ & 256 & 20M & 9.2
        & $3{\times}28,14,2{\times}21$
        & $3{\times}64,4,2{\times}2$ & 360k & 0.999\\
        10.5 & 64 & 1 & 0.0156 & $-0.000801$ & $67(2)$ & 256 & 20M & 9.2
        & $3{\times}28,14,2{\times}21$
        & $3{\times}64,4,2{\times}2$ & 360k & 0.998\\
        \colrule
        \multicolumn{13}{l}{\rule{0pt}{2.5ex}\emph{UV-pretrained}}\\
        9 & 128 & 16 & 0.125 & $-0.0349$ & $71.9(5)$ & 16 & 128k & 2.3
        & $3{\times}28,7,14,2{\times}21$
        & $3{\times}64,8,4,2{\times}2$ & 376k & 0.926\\
        9 & 256 & 32 & 0.125 & $-0.0349$ & $97.0(6)$ & 16 & 128k & 2.4
        & $3{\times}28,2{\times}7,14,2{\times}21$
        & $3{\times}64,16,8,4,2{\times}2$ & 401k & 0.774\\
        9 & 512 & 64 & 0.125 & $-0.0349$ & $105.4(8)$ & 16 & 128k & 4.3
        & $3{\times}28,3{\times}7,14,2{\times}21$
        & $3{\times}64,2{\times}16,8,4,2{\times}2$ & 427k & 0.430\\
        9 & 512 & 32 & 0.0625 & $-0.0100$ & $191(4)$ & 16 & 128k & 4.3
        & $3{\times}28,3{\times}7,14,2{\times}21$
        & $3{\times}64,2{\times}16,8,4,2{\times}2$ & 427k & 0.684\\
        9 & 128 & 4 & 0.0313 & $-0.00283$ & $97.4(5)$ & 16 & 128k & 2.1
        & $3{\times}28,7,14,2{\times}21$
        & $3{\times}64,8,4,2{\times}2$ & 376k & 0.974\\
        9 & 256 & 8 & 0.0313 & $-0.00283$ & $171(1)$ & 16 & 128k & 2.3
        & $3{\times}28,2{\times}7,14,2{\times}21$
        & $3{\times}64,16,8,4,2{\times}2$ & 401k & 0.938\\
        9 & 512 & 16 & 0.0313 & $-0.00283$ & $278(2)$ & 16 & 128k & 4.2
        & $3{\times}28,3{\times}7,14,2{\times}21$
        & $3{\times}64,2{\times}16,8,4,2{\times}2$ & 427k & 0.829\\
        9 & 1024 & 32 & 0.0313 & $-0.00283$ & $371(4)$ & 16 & 128k & 18
        & $3{\times}28,4{\times}7,14,2{\times}21$
        & $3{\times}64,3{\times}16,8,4,2{\times}2$ & 452k & 0.532\\
        9 & 2048 & 32 & 0.0156 & $-0.000788$ & $738(5)$ & 4 & 32k & 19
        & $3{\times}28,5{\times}7,14,2{\times}21$
        & $3{\times}64,4{\times}16,8,4,2{\times}2$ & 478k & 0.194\\
        10.5 & 128 & 16 & 0.125 & $-0.0357$ & $99.4(6)$ & 16 & 128k & 2.1
        & $3{\times}28,7,14,2{\times}21$
        & $3{\times}64,8,4,2{\times}2$ & 376k & 0.908\\
        10.5 & 256 & 32 & 0.125 & $-0.0357$ & $186(1)$ & 16 & 128k & 2.3
        & $3{\times}28,2{\times}7,14,2{\times}21$
        & $3{\times}64,16,8,4,2{\times}2$ & 401k & 0.703\\
        10.5 & 512 & 64 & 0.125 & $-0.0357$ & $314(2)$ & 16 & 128k & 4.3
        & $3{\times}28,3{\times}7,14,2{\times}21$
        & $3{\times}64,2{\times}16,8,4,2{\times}2$ & 427k & 0.383\\
        10.5 & 512 & 32 & 0.0625 & $-0.0102$ & $350(7)$ & 16 & 128k & 4.2
        & $3{\times}28,3{\times}7,14,2{\times}21$
        & $3{\times}64,2{\times}16,8,4,2{\times}2$ & 427k & 0.648\\
        10.5 & 128 & 4 & 0.0313 & $-0.00288$ & $103.4(6)$ & 16 & 128k & 2.1
        & $3{\times}28,7,14,2{\times}21$
        & $3{\times}64,8,4,2{\times}2$ & 376k & 0.978\\
        10.5 & 256 & 8 & 0.0313 & $-0.00288$ & $198(1)$ & 16 & 128k & 2.3
        & $3{\times}28,2{\times}7,14,2{\times}21$
        & $3{\times}64,16,8,4,2{\times}2$ & 401k & 0.917\\
        10.5 & 512 & 16 & 0.0313 & $-0.00288$ & $383(4)$ & 16 & 128k & 4.3
        & $3{\times}28,3{\times}7,14,2{\times}21$
        & $3{\times}64,2{\times}16,8,4,2{\times}2$ & 427k & 0.808\\
        10.5 & 1024 & 32 & 0.0313 & $-0.00288$ & $695(6)$ & 16 & 128k & 18
        & $3{\times}28,4{\times}7,14,2{\times}21$
        & $3{\times}64,3{\times}16,8,4,2{\times}2$ & 452k & 0.486\\
        10.5 & 2048 & 32 & 0.0156 & $-0.000801$ & $1400(20)$ & 4 & 32k & 19
        & $3{\times}28,5{\times}7,14,2{\times}21$
        & $3{\times}64,4{\times}16,8,4,2{\times}2$ & 478k & 0.166\\
      \end{tabular}
    \end{ruledtabular}
    \caption{MR flows: coupling point, physical volume $\smash{L\sqrt{\lambda}}$, reference value
      of $\xi_2/a$ from HMC, training batch size, number of training samples and GPU hours
      (both of the second phase only for the UV-pretrained flows) on NVIDIA A100-80 GPUs
      connected with NVLink, with 1 to 4 GPUs per run, numbers $n_P$ and $n_Q$ of pre
      and post couplings at each level, from the finest to the coarsest ($k{\times}n$
      stands for $k$ consecutive levels with $n$ couplings), number of trainable
      parameters, and ESS of the final flow from 8192 samples, averaged over the seeds (at
      the initial learning rate $10^{-3}$ for the flows trained from scratch).}
    \label{S-tab:mr}
  \end{table*}
  \section{Comparison with published samplers}
  \label{S-sec:comparison}
  \emph{Multilevel sampler of Ref.~\cite{S-Singha:2026slc}.} This exact multilevel
  sampler is the closest published work to our MR flows. Its benchmark results, in
  Sec.~IV of Ref.~\cite{S-Singha:2026slc}, are at the bare couplings $\kappa=0.2705$ and
  $\lambda_h=0.022$ of the hopping parametrization, for lattice sizes $N=32$ to 256. With
  $\phi=\smash{\sqrt{2\kappa}}\,\phi_h$, this is the action of the Letter with
  $a^2m^2=(1-2\lambda_h)/\kappa-4=-0.466$ and $a^2\lambda=\lambda_h/\kappa^2=0.301$, \ie
  $\smash{a\sqrt{\lambda}}=0.548$ and $g\simeq9.7$. Unlike on our lines of constant physics, the
  physical volume therefore grows with $N$, and our FA+2SW ensembles give $\xi_2/a=23$,
  41, 62 and 76 at $N=32$, 64, 128 and 256. The authors released their code and trained
  models~\cite{S-Singha:2026code}, together with their implementations of the
  super-resolving flows (SR-NF) of Ref.~\cite{S-Bauer:2024byr} and of the dense equivariant
  continuous flow (CNF) of Ref.~\cite{S-Gerdes:2022eve} (Appendix~B of
  Ref.~\cite{S-Singha:2026slc}).

  We trained MR flows at this point with the recipe of \cref{S-sec:mr}, changing only the
  action, and evaluated them together with the released models, using the scripts and
  protocol of Ref.~\cite{S-Singha:2026slc}: the ESS from 100k samples, as in its Fig.~5,
  and the integrated autocorrelation time of $|M|$ in an independence Metropolis chain
  with the flow as proposal, as in its Table~I. The released models reproduce the
  published values. The MR flows have the highest ESS at every $N$, namely 0.94, 0.79,
  0.43 and 0.037 at $N=32$, 64, 128 and 256, against 0.85, 0.66, 0.24 and 0.0087 for the
  multilevel sampler. The SR-NF models, released up to $N=128$, have an ESS of 0.67,
  0.17 and 0.0031 at $N=32$, 64 and 128, and the dense CNF, released up to $N=64$, 0.87
  and 0.69 at $N=32$ and 64; we did not run the original code of
  Ref.~\cite{S-Bauer:2024byr} at its own benchmark points. The MR flows also have the
  lowest $\tau_{\mathrm{int}}(|M|)$, except against the dense CNF at $N=64$, where both
  are about 1. These MR flows, however, use more training samples than the released
  models, by a factor of 1.6 to 8.

  We therefore also compared the MR flows with the multilevel sampler at equal numbers of
  training samples, taking as budgets those of the released multilevel models, namely 1M,
  1.6M and 0.55M samples at $N=64$, 128 and 256. For this comparison, we trained new MR
  flows with the batch sizes of Ref.~\cite{S-Singha:2026slc} and a learning-rate decay
  ending at the budget, and we continued the released multilevel runs beyond their budget
  with their own code. At $N=64$ and 1M samples, the multilevel sampler is slightly
  ahead, with an ESS of 0.66 against 0.632(13) over three seeds, while at 2M samples the
  MR flow reaches 0.79 against 0.68. At $N=128$ and 256, the MR flows reach an ESS of
  0.393(29) and 0.034(11) over three seeds, against 0.24 and 0.0087, \ie 1.6 and 3.9
  times higher, with a $\tau_{\mathrm{int}}(|M|)$ 1.7 and 4.4 times lower. Beyond their
  budget, the multilevel runs improve little, whereas the MR flows keep improving. These
  results use a single training seed, except where stated, and a single evaluation;
  repeated evaluations change $\tau_{\mathrm{int}}(|M|)$ by up to about 20\%.
  \section{Software}
  \label{S-sec:software}
  All flows are implemented in PyTorch~\cite{S-Paszke:2019pyt}, including the DWT and its
  inverse, which are strided convolutions with the fixed wavelet filters. The coupling
  layers of MR flows are small periodic convolutions with 1 to 16 channels, where the
  cuDNN library, tuned for wide layers, is inefficient. We therefore rewrote these
  convolutions as Triton~\cite{S-Tillet:2019tri} kernels that handle the periodic boundary
  conditions internally, compiled the coupling layers with \texttt{torch.compile}, and
  replay each training step as a CUDA graph. On an A100 GPU, a forward and backward pass
  through a $1\to16\to2$ network with $3\times3$ kernels is 2 to 3 times faster than
  padding followed by cuDNN for $N\leq256$, 5 times faster at $N=1024$ and 14 times at
  $N=2048$. For the MR flows of \cref{S-sec:comparison}, these optimizations make a
  training step 3.6 to 5 times faster than with plain PyTorch convolutions from $N=64$ to
  256. Comparisons of training cost between samplers therefore depend strongly on the
  implementation: on the same GPU model, these MR flows need 7 to 17 times less GPU time
  per training sample than the multilevel sampler of Ref.~\cite{S-Singha:2026slc}, but
  only 1.3 to 3.4 times less without our optimizations. For this reason, \cref{S-sec:comparison} compares samplers at equal
  numbers of training samples rather than equal training time. All code and data of
  this work will be released publicly in early 2027.


\begin{thebibliography}{46}%
\makeatletter
\providecommand \@ifxundefined [1]{%
 \@ifx{#1\undefined}
}%
\providecommand \@ifnum [1]{%
 \ifnum #1\expandafter \@firstoftwo
 \else \expandafter \@secondoftwo
 \fi
}%
\providecommand \@ifx [1]{%
 \ifx #1\expandafter \@firstoftwo
 \else \expandafter \@secondoftwo
 \fi
}%
\providecommand \natexlab [1]{#1}%
\providecommand \enquote  [1]{``#1''}%
\providecommand \bibnamefont  [1]{#1}%
\providecommand \bibfnamefont [1]{#1}%
\providecommand \citenamefont [1]{#1}%
\providecommand \href@noop [0]{\@secondoftwo}%
\providecommand \href [0]{\begingroup \@sanitize@url \@href}%
\providecommand \@href[1]{\@@startlink{#1}\@@href}%
\providecommand \@@href[1]{\endgroup#1\@@endlink}%
\providecommand \@sanitize@url [0]{\catcode `\\12\catcode `\$12\catcode
  `\&12\catcode `\#12\catcode `\^12\catcode `\_12\catcode `\%12\relax}%
\providecommand \@@startlink[1]{}%
\providecommand \@@endlink[0]{}%
\providecommand \url  [0]{\begingroup\@sanitize@url \@url }%
\providecommand \@url [1]{\endgroup\@href {#1}{\urlprefix }}%
\providecommand \urlprefix  [0]{URL }%
\providecommand \Eprint [0]{\href }%
\providecommand \doibase [0]{https://doi.org/}%
\providecommand \selectlanguage [0]{\@gobble}%
\providecommand \bibinfo  [0]{\@secondoftwo}%
\providecommand \bibfield  [0]{\@secondoftwo}%
\providecommand \translation [1]{[#1]}%
\providecommand \BibitemOpen [0]{}%
\providecommand \bibitemStop [0]{}%
\providecommand \bibitemNoStop [0]{.\EOS\space}%
\providecommand \EOS [0]{\spacefactor3000\relax}%
\providecommand \BibitemShut  [1]{\csname bibitem#1\endcsname}%
\let\auto@bib@innerbib\@empty
%
\bibitem [{\citenamefont {Metropolis}\ \emph {et~al.}(1953)\citenamefont
  {Metropolis}, \citenamefont {Rosenbluth}, \citenamefont {Rosenbluth},
  \citenamefont {Teller},\ and\ \citenamefont {Teller}}]{Metropolis:1953am}%
  \BibitemOpen
  \bibfield  {author} {\bibinfo {author} {\bibfnamefont {N.}~\bibnamefont
  {Metropolis}}, \bibinfo {author} {\bibfnamefont {A.~W.}\ \bibnamefont
  {Rosenbluth}}, \bibinfo {author} {\bibfnamefont {M.~N.}\ \bibnamefont
  {Rosenbluth}}, \bibinfo {author} {\bibfnamefont {A.~H.}\ \bibnamefont
  {Teller}},\ and\ \bibinfo {author} {\bibfnamefont {E.}~\bibnamefont
  {Teller}},\ }\bibfield  {title} {\bibinfo {title} {{Equation of state
  calculations by fast computing machines}},\ }\href
  {https://doi.org/10.1063/1.1699114} {\bibfield  {journal} {\bibinfo
  {journal} {J. Chem. Phys.}\ }\textbf {\bibinfo {volume} {21}},\ \bibinfo
  {pages} {1087} (\bibinfo {year} {1953})}\BibitemShut {NoStop}%
\bibitem [{\citenamefont {Duane}\ \emph {et~al.}(1987)\citenamefont {Duane},
  \citenamefont {Kennedy}, \citenamefont {Pendleton},\ and\ \citenamefont
  {Roweth}}]{Duane:1987de}%
  \BibitemOpen
  \bibfield  {author} {\bibinfo {author} {\bibfnamefont {S.}~\bibnamefont
  {Duane}}, \bibinfo {author} {\bibfnamefont {A.~D.}\ \bibnamefont {Kennedy}},
  \bibinfo {author} {\bibfnamefont {B.~J.}\ \bibnamefont {Pendleton}},\ and\
  \bibinfo {author} {\bibfnamefont {D.}~\bibnamefont {Roweth}},\ }\bibfield
  {title} {\bibinfo {title} {{Hybrid Monte Carlo}},\ }\href
  {https://doi.org/10.1016/0370-2693(87)91197-X} {\bibfield  {journal}
  {\bibinfo  {journal} {Phys. Lett. B}\ }\textbf {\bibinfo {volume} {195}},\
  \bibinfo {pages} {216} (\bibinfo {year} {1987})}\BibitemShut {NoStop}%
\bibitem [{\citenamefont {Wolff}(1990)}]{Wolff:1989wq}%
  \BibitemOpen
  \bibfield  {author} {\bibinfo {author} {\bibfnamefont {U.}~\bibnamefont
  {Wolff}},\ }\bibfield  {title} {\bibinfo {title} {{Critical slowing down}},\
  }\href {https://doi.org/10.1016/0920-5632(90)90224-I} {\bibfield  {journal}
  {\bibinfo  {journal} {Nucl. Phys. B Proc. Suppl.}\ }\textbf {\bibinfo
  {volume} {17}},\ \bibinfo {pages} {93} (\bibinfo {year} {1990})}\BibitemShut
  {NoStop}%
\bibitem [{\citenamefont {Swendsen}\ and\ \citenamefont
  {Wang}(1987)}]{Swendsen:1987ce}%
  \BibitemOpen
  \bibfield  {author} {\bibinfo {author} {\bibfnamefont {R.~H.}\ \bibnamefont
  {Swendsen}}\ and\ \bibinfo {author} {\bibfnamefont {J.-S.}\ \bibnamefont
  {Wang}},\ }\bibfield  {title} {\bibinfo {title} {{Nonuniversal critical
  dynamics in Monte Carlo simulations}},\ }\href
  {https://doi.org/10.1103/PhysRevLett.58.86} {\bibfield  {journal} {\bibinfo
  {journal} {Phys. Rev. Lett.}\ }\textbf {\bibinfo {volume} {58}},\ \bibinfo
  {pages} {86} (\bibinfo {year} {1987})}\BibitemShut {NoStop}%
\bibitem [{\citenamefont {Wolff}(1989)}]{Wolff:1988uh}%
  \BibitemOpen
  \bibfield  {author} {\bibinfo {author} {\bibfnamefont {U.}~\bibnamefont
  {Wolff}},\ }\bibfield  {title} {\bibinfo {title} {{Collective Monte Carlo
  Updating for Spin Systems}},\ }\href
  {https://doi.org/10.1103/PhysRevLett.62.361} {\bibfield  {journal} {\bibinfo
  {journal} {Phys. Rev. Lett.}\ }\textbf {\bibinfo {volume} {62}},\ \bibinfo
  {pages} {361} (\bibinfo {year} {1989})}\BibitemShut {NoStop}%
\bibitem [{\citenamefont {Brower}\ and\ \citenamefont
  {Tamayo}(1989)}]{Brower:1989mt}%
  \BibitemOpen
  \bibfield  {author} {\bibinfo {author} {\bibfnamefont {R.~C.}\ \bibnamefont
  {Brower}}\ and\ \bibinfo {author} {\bibfnamefont {P.}~\bibnamefont
  {Tamayo}},\ }\bibfield  {title} {\bibinfo {title} {{Embedded Dynamics for
  $\phi^4$ Theory}},\ }\href {https://doi.org/10.1103/PhysRevLett.62.1087}
  {\bibfield  {journal} {\bibinfo  {journal} {Phys. Rev. Lett.}\ }\textbf
  {\bibinfo {volume} {62}},\ \bibinfo {pages} {1087} (\bibinfo {year}
  {1989})}\BibitemShut {NoStop}%
\bibitem [{\citenamefont {Goodman}\ and\ \citenamefont
  {Sokal}(1986)}]{Goodman:1986pv}%
  \BibitemOpen
  \bibfield  {author} {\bibinfo {author} {\bibfnamefont {J.}~\bibnamefont
  {Goodman}}\ and\ \bibinfo {author} {\bibfnamefont {A.~D.}\ \bibnamefont
  {Sokal}},\ }\bibfield  {title} {\bibinfo {title} {{Multigrid Monte Carlo
  Method for Lattice Field Theories}},\ }\href
  {https://doi.org/10.1103/PhysRevLett.56.1015} {\bibfield  {journal} {\bibinfo
   {journal} {Phys. Rev. Lett.}\ }\textbf {\bibinfo {volume} {56}},\ \bibinfo
  {pages} {1015} (\bibinfo {year} {1986})}\BibitemShut {NoStop}%
\bibitem [{\citenamefont {Del~Debbio}\ \emph {et~al.}(2004)\citenamefont
  {Del~Debbio}, \citenamefont {Manca},\ and\ \citenamefont
  {Vicari}}]{DelDebbio:2004xh}%
  \BibitemOpen
  \bibfield  {author} {\bibinfo {author} {\bibfnamefont {L.}~\bibnamefont
  {Del~Debbio}}, \bibinfo {author} {\bibfnamefont {G.~M.}\ \bibnamefont
  {Manca}},\ and\ \bibinfo {author} {\bibfnamefont {E.}~\bibnamefont
  {Vicari}},\ }\bibfield  {title} {\bibinfo {title} {{Critical slowing down of
  topological modes}},\ }\href {https://doi.org/10.1016/j.physletb.2004.05.038}
  {\bibfield  {journal} {\bibinfo  {journal} {Phys. Lett. B}\ }\textbf
  {\bibinfo {volume} {594}},\ \bibinfo {pages} {315} (\bibinfo {year}
  {2004})},\ \Eprint {https://arxiv.org/abs/hep-lat/0403001}
  {arXiv:hep-lat/0403001} \BibitemShut {NoStop}%
\bibitem [{\citenamefont {Schaefer}\ \emph {et~al.}(2011)\citenamefont
  {Schaefer}, \citenamefont {Sommer},\ and\ \citenamefont
  {Virotta}}]{Schaefer:2010hu}%
  \BibitemOpen
  \bibfield  {author} {\bibinfo {author} {\bibfnamefont {S.}~\bibnamefont
  {Schaefer}}, \bibinfo {author} {\bibfnamefont {R.}~\bibnamefont {Sommer}},\
  and\ \bibinfo {author} {\bibfnamefont {F.}~\bibnamefont {Virotta}} (\bibinfo
  {collaboration} {ALPHA}),\ }\bibfield  {title} {\bibinfo {title} {{Critical
  slowing down and error analysis in lattice QCD simulations}},\ }\href
  {https://doi.org/10.1016/j.nuclphysb.2010.11.020} {\bibfield  {journal}
  {\bibinfo  {journal} {Nucl. Phys. B}\ }\textbf {\bibinfo {volume} {845}},\
  \bibinfo {pages} {93} (\bibinfo {year} {2011})},\ \Eprint
  {https://arxiv.org/abs/1009.5228} {arXiv:1009.5228 [hep-lat]} \BibitemShut
  {NoStop}%
\bibitem [{\citenamefont {L{\"u}scher}\ and\ \citenamefont
  {Schaefer}(2013)}]{Luscher:2012av}%
  \BibitemOpen
  \bibfield  {author} {\bibinfo {author} {\bibfnamefont {M.}~\bibnamefont
  {L{\"u}scher}}\ and\ \bibinfo {author} {\bibfnamefont {S.}~\bibnamefont
  {Schaefer}},\ }\bibfield  {title} {\bibinfo {title} {{Lattice QCD with open
  boundary conditions and twisted-mass reweighting}},\ }\href
  {https://doi.org/10.1016/j.cpc.2012.10.003} {\bibfield  {journal} {\bibinfo
  {journal} {Comput. Phys. Commun.}\ }\textbf {\bibinfo {volume} {184}},\
  \bibinfo {pages} {519} (\bibinfo {year} {2013})},\ \Eprint
  {https://arxiv.org/abs/1206.2809} {arXiv:1206.2809 [hep-lat]} \BibitemShut
  {NoStop}%
\bibitem [{\citenamefont {Finkenrath}(2023)}]{Finkenrath:2023sjg}%
  \BibitemOpen
  \bibfield  {author} {\bibinfo {author} {\bibfnamefont {J.}~\bibnamefont
  {Finkenrath}},\ }\bibfield  {title} {\bibinfo {title} {{Review on Algorithms
  for dynamical fermions}},\ }\href {https://doi.org/10.22323/1.430.0227}
  {\bibfield  {journal} {\bibinfo  {journal} {PoS}\ }\textbf {\bibinfo {volume}
  {LATTICE2022}},\ \bibinfo {pages} {227} (\bibinfo {year} {2023})},\ \Eprint
  {https://arxiv.org/abs/2402.11704} {arXiv:2402.11704 [hep-lat]} \BibitemShut
  {NoStop}%
\bibitem [{\citenamefont {Albergo}\ \emph {et~al.}(2019)\citenamefont
  {Albergo}, \citenamefont {Kanwar},\ and\ \citenamefont
  {Shanahan}}]{Albergo:2019eim}%
  \BibitemOpen
  \bibfield  {author} {\bibinfo {author} {\bibfnamefont {M.~S.}\ \bibnamefont
  {Albergo}}, \bibinfo {author} {\bibfnamefont {G.}~\bibnamefont {Kanwar}},\
  and\ \bibinfo {author} {\bibfnamefont {P.~E.}\ \bibnamefont {Shanahan}},\
  }\bibfield  {title} {\bibinfo {title} {{Flow-based generative models for
  Markov chain Monte Carlo in lattice field theory}},\ }\href
  {https://doi.org/10.1103/PhysRevD.100.034515} {\bibfield  {journal} {\bibinfo
   {journal} {Phys. Rev. D}\ }\textbf {\bibinfo {volume} {100}},\ \bibinfo
  {pages} {034515} (\bibinfo {year} {2019})},\ \Eprint
  {https://arxiv.org/abs/1904.12072} {arXiv:1904.12072 [hep-lat]} \BibitemShut
  {NoStop}%
\bibitem [{\citenamefont {Kanwar}\ \emph {et~al.}(2020)\citenamefont {Kanwar},
  \citenamefont {Albergo}, \citenamefont {Boyda}, \citenamefont {Cranmer},
  \citenamefont {Hackett}, \citenamefont {Racani{\`e}re}, \citenamefont
  {Rezende},\ and\ \citenamefont {Shanahan}}]{Kanwar:2020xzo}%
  \BibitemOpen
  \bibfield  {author} {\bibinfo {author} {\bibfnamefont {G.}~\bibnamefont
  {Kanwar}}, \bibinfo {author} {\bibfnamefont {M.~S.}\ \bibnamefont {Albergo}},
  \bibinfo {author} {\bibfnamefont {D.}~\bibnamefont {Boyda}}, \bibinfo
  {author} {\bibfnamefont {K.}~\bibnamefont {Cranmer}}, \bibinfo {author}
  {\bibfnamefont {D.~C.}\ \bibnamefont {Hackett}}, \bibinfo {author}
  {\bibfnamefont {S.}~\bibnamefont {Racani{\`e}re}}, \bibinfo {author}
  {\bibfnamefont {D.~J.}\ \bibnamefont {Rezende}},\ and\ \bibinfo {author}
  {\bibfnamefont {P.~E.}\ \bibnamefont {Shanahan}},\ }\bibfield  {title}
  {\bibinfo {title} {{Equivariant flow-based sampling for lattice gauge
  theory}},\ }\href {https://doi.org/10.1103/PhysRevLett.125.121601} {\bibfield
   {journal} {\bibinfo  {journal} {Phys. Rev. Lett.}\ }\textbf {\bibinfo
  {volume} {125}},\ \bibinfo {pages} {121601} (\bibinfo {year} {2020})},\
  \Eprint {https://arxiv.org/abs/2003.06413} {arXiv:2003.06413 [hep-lat]}
  \BibitemShut {NoStop}%
\bibitem [{\citenamefont {Albergo}\ \emph {et~al.}(2022)\citenamefont
  {Albergo}, \citenamefont {Boyda}, \citenamefont {Cranmer}, \citenamefont
  {Hackett}, \citenamefont {Kanwar}, \citenamefont {Racani{\`e}re},
  \citenamefont {Rezende}, \citenamefont {Romero-L{\'o}pez}, \citenamefont
  {Shanahan},\ and\ \citenamefont {Urban}}]{Albergo:2022qfi}%
  \BibitemOpen
  \bibfield  {author} {\bibinfo {author} {\bibfnamefont {M.~S.}\ \bibnamefont
  {Albergo}}, \bibinfo {author} {\bibfnamefont {D.}~\bibnamefont {Boyda}},
  \bibinfo {author} {\bibfnamefont {K.}~\bibnamefont {Cranmer}}, \bibinfo
  {author} {\bibfnamefont {D.~C.}\ \bibnamefont {Hackett}}, \bibinfo {author}
  {\bibfnamefont {G.}~\bibnamefont {Kanwar}}, \bibinfo {author} {\bibfnamefont
  {S.}~\bibnamefont {Racani{\`e}re}}, \bibinfo {author} {\bibfnamefont {D.~J.}\
  \bibnamefont {Rezende}}, \bibinfo {author} {\bibfnamefont {F.}~\bibnamefont
  {Romero-L{\'o}pez}}, \bibinfo {author} {\bibfnamefont {P.~E.}\ \bibnamefont
  {Shanahan}},\ and\ \bibinfo {author} {\bibfnamefont {J.~M.}\ \bibnamefont
  {Urban}},\ }\bibfield  {title} {\bibinfo {title} {{Flow-based sampling in the
  lattice Schwinger model at criticality}},\ }\href
  {https://doi.org/10.1103/PhysRevD.106.014514} {\bibfield  {journal} {\bibinfo
   {journal} {Phys. Rev. D}\ }\textbf {\bibinfo {volume} {106}},\ \bibinfo
  {pages} {014514} (\bibinfo {year} {2022})},\ \Eprint
  {https://arxiv.org/abs/2202.11712} {arXiv:2202.11712 [hep-lat]} \BibitemShut
  {NoStop}%
\bibitem [{\citenamefont {Del~Debbio}\ \emph {et~al.}(2021)\citenamefont
  {Del~Debbio}, \citenamefont {Rossney},\ and\ \citenamefont
  {Wilson}}]{DelDebbio:2021qwf}%
  \BibitemOpen
  \bibfield  {author} {\bibinfo {author} {\bibfnamefont {L.}~\bibnamefont
  {Del~Debbio}}, \bibinfo {author} {\bibfnamefont {J.~M.}\ \bibnamefont
  {Rossney}},\ and\ \bibinfo {author} {\bibfnamefont {M.}~\bibnamefont
  {Wilson}},\ }\bibfield  {title} {\bibinfo {title} {{Efficient modeling of
  trivializing maps for lattice $\phi^4$ theory using normalizing flows: A
  first look at scalability}},\ }\href
  {https://doi.org/10.1103/PhysRevD.104.094507} {\bibfield  {journal} {\bibinfo
   {journal} {Phys. Rev. D}\ }\textbf {\bibinfo {volume} {104}},\ \bibinfo
  {pages} {094507} (\bibinfo {year} {2021})},\ \Eprint
  {https://arxiv.org/abs/2105.12481} {arXiv:2105.12481 [hep-lat]} \BibitemShut
  {NoStop}%
\bibitem [{\citenamefont {L{\"u}scher}(2010)}]{Luscher:2009eq}%
  \BibitemOpen
  \bibfield  {author} {\bibinfo {author} {\bibfnamefont {M.}~\bibnamefont
  {L{\"u}scher}},\ }\bibfield  {title} {\bibinfo {title} {{Trivializing maps,
  the Wilson flow and the HMC algorithm}},\ }\href
  {https://doi.org/10.1007/s00220-009-0953-7} {\bibfield  {journal} {\bibinfo
  {journal} {Commun. Math. Phys.}\ }\textbf {\bibinfo {volume} {293}},\
  \bibinfo {pages} {899} (\bibinfo {year} {2010})},\ \Eprint
  {https://arxiv.org/abs/0907.5491} {arXiv:0907.5491 [hep-lat]} \BibitemShut
  {NoStop}%
\bibitem [{\citenamefont {Rezende}\ and\ \citenamefont
  {Mohamed}(2015)}]{Rezende:2015ocs}%
  \BibitemOpen
  \bibfield  {author} {\bibinfo {author} {\bibfnamefont {D.~J.}\ \bibnamefont
  {Rezende}}\ and\ \bibinfo {author} {\bibfnamefont {S.}~\bibnamefont
  {Mohamed}},\ }\bibfield  {title} {\bibinfo {title} {{Variational Inference
  with Normalizing Flows}},\ }in\ \href@noop {} {\emph {\bibinfo {booktitle}
  {{Proceedings of the 32nd International Conference on Machine Learning}}}},\
  \bibinfo {series} {Proceedings of Machine Learning Research}, Vol.~\bibinfo
  {volume} {37}\ (\bibinfo {year} {2015})\ pp.\ \bibinfo {pages} {1530--1538},\
  \Eprint {https://arxiv.org/abs/1505.05770} {arXiv:1505.05770 [stat.ML]}
  \BibitemShut {NoStop}%
\bibitem [{\citenamefont {Bronzin}\ \emph {et~al.}(2019)\citenamefont
  {Bronzin}, \citenamefont {De~Palma},\ and\ \citenamefont
  {Guagnelli}}]{Bronzin:2018tqz}%
  \BibitemOpen
  \bibfield  {author} {\bibinfo {author} {\bibfnamefont {S.}~\bibnamefont
  {Bronzin}}, \bibinfo {author} {\bibfnamefont {B.}~\bibnamefont {De~Palma}},\
  and\ \bibinfo {author} {\bibfnamefont {M.}~\bibnamefont {Guagnelli}},\
  }\bibfield  {title} {\bibinfo {title} {{New Monte Carlo determination of the
  critical coupling in $\phi^4_2$ theory}},\ }\href
  {https://doi.org/10.1103/PhysRevD.99.034508} {\bibfield  {journal} {\bibinfo
  {journal} {Phys. Rev. D}\ }\textbf {\bibinfo {volume} {99}},\ \bibinfo
  {pages} {034508} (\bibinfo {year} {2019})},\ \Eprint
  {https://arxiv.org/abs/1807.03381} {arXiv:1807.03381 [hep-lat]} \BibitemShut
  {NoStop}%
\bibitem [{\citenamefont {D{\"u}rr}\ and\ \citenamefont
  {Kiel}(2026)}]{Durr:2025hfu}%
  \BibitemOpen
  \bibfield  {author} {\bibinfo {author} {\bibfnamefont {S.}~\bibnamefont
  {D{\"u}rr}}\ and\ \bibinfo {author} {\bibfnamefont {T.~S.~H.}\ \bibnamefont
  {Kiel}},\ }\bibfield  {title} {\bibinfo {title} {{Critical coupling in
  $\phi^4_2$ theory}},\ }\href {https://doi.org/10.1103/jx2b-kxwc} {\bibfield
  {journal} {\bibinfo  {journal} {Phys. Rev. D}\ }\textbf {\bibinfo {volume}
  {113}},\ \bibinfo {pages} {114520} (\bibinfo {year} {2026})},\ \Eprint
  {https://arxiv.org/abs/2512.16536} {arXiv:2512.16536 [hep-lat]} \BibitemShut
  {NoStop}%
\bibitem [{\citenamefont {Vanhecke}\ \emph {et~al.}(2022)\citenamefont
  {Vanhecke}, \citenamefont {Verstraete},\ and\ \citenamefont
  {Van~Acoleyen}}]{Vanhecke:2021noi}%
  \BibitemOpen
  \bibfield  {author} {\bibinfo {author} {\bibfnamefont {B.}~\bibnamefont
  {Vanhecke}}, \bibinfo {author} {\bibfnamefont {F.}~\bibnamefont
  {Verstraete}},\ and\ \bibinfo {author} {\bibfnamefont {K.}~\bibnamefont
  {Van~Acoleyen}},\ }\bibfield  {title} {\bibinfo {title} {{Entanglement
  scaling for $\lambda\phi^4_2$}},\ }\href
  {https://doi.org/10.1103/PhysRevD.106.L071501} {\bibfield  {journal}
  {\bibinfo  {journal} {Phys. Rev. D}\ }\textbf {\bibinfo {volume} {106}},\
  \bibinfo {pages} {L071501} (\bibinfo {year} {2022})},\ \Eprint
  {https://arxiv.org/abs/2104.10564} {arXiv:2104.10564 [hep-lat]} \BibitemShut
  {NoStop}%
\bibitem [{\citenamefont {Nicoli}\ \emph {et~al.}(2021)\citenamefont {Nicoli},
  \citenamefont {Anders}, \citenamefont {Funcke}, \citenamefont {Hartung},
  \citenamefont {Jansen}, \citenamefont {Kessel}, \citenamefont {Nakajima},\
  and\ \citenamefont {Stornati}}]{Nicoli:2020njz}%
  \BibitemOpen
  \bibfield  {author} {\bibinfo {author} {\bibfnamefont {K.~A.}\ \bibnamefont
  {Nicoli}}, \bibinfo {author} {\bibfnamefont {C.~J.}\ \bibnamefont {Anders}},
  \bibinfo {author} {\bibfnamefont {L.}~\bibnamefont {Funcke}}, \bibinfo
  {author} {\bibfnamefont {T.}~\bibnamefont {Hartung}}, \bibinfo {author}
  {\bibfnamefont {K.}~\bibnamefont {Jansen}}, \bibinfo {author} {\bibfnamefont
  {P.}~\bibnamefont {Kessel}}, \bibinfo {author} {\bibfnamefont
  {S.}~\bibnamefont {Nakajima}},\ and\ \bibinfo {author} {\bibfnamefont
  {P.}~\bibnamefont {Stornati}},\ }\bibfield  {title} {\bibinfo {title}
  {{Estimation of Thermodynamic Observables in Lattice Field Theories with Deep
  Generative Models}},\ }\href {https://doi.org/10.1103/PhysRevLett.126.032001}
  {\bibfield  {journal} {\bibinfo  {journal} {Phys. Rev. Lett.}\ }\textbf
  {\bibinfo {volume} {126}},\ \bibinfo {pages} {032001} (\bibinfo {year}
  {2021})},\ \Eprint {https://arxiv.org/abs/2007.07115} {arXiv:2007.07115
  [hep-lat]} \BibitemShut {NoStop}%
\bibitem [{\citenamefont {Vaitl}\ \emph {et~al.}(2022)\citenamefont {Vaitl},
  \citenamefont {Nicoli}, \citenamefont {Nakajima},\ and\ \citenamefont
  {Kessel}}]{Vaitl:2022}%
  \BibitemOpen
  \bibfield  {author} {\bibinfo {author} {\bibfnamefont {L.}~\bibnamefont
  {Vaitl}}, \bibinfo {author} {\bibfnamefont {K.~A.}\ \bibnamefont {Nicoli}},
  \bibinfo {author} {\bibfnamefont {S.}~\bibnamefont {Nakajima}},\ and\
  \bibinfo {author} {\bibfnamefont {P.}~\bibnamefont {Kessel}},\ }\bibfield
  {title} {\bibinfo {title} {{Gradients should stay on path: better estimators
  of the reverse- and forward KL divergence for normalizing flows}},\ }\href
  {https://doi.org/10.1088/2632-2153/ac9455} {\bibfield  {journal} {\bibinfo
  {journal} {Mach. Learn. Sci. Tech.}\ }\textbf {\bibinfo {volume} {3}},\
  \bibinfo {pages} {045006} (\bibinfo {year} {2022})},\ \Eprint
  {https://arxiv.org/abs/2207.08219} {arXiv:2207.08219} \BibitemShut {NoStop}%
\bibitem [{\citenamefont {Nicoli}\ \emph {et~al.}(2023)\citenamefont {Nicoli},
  \citenamefont {Anders}, \citenamefont {Hartung}, \citenamefont {Jansen},
  \citenamefont {Kessel},\ and\ \citenamefont {Nakajima}}]{Nicoli:2023qsl}%
  \BibitemOpen
  \bibfield  {author} {\bibinfo {author} {\bibfnamefont {K.~A.}\ \bibnamefont
  {Nicoli}}, \bibinfo {author} {\bibfnamefont {C.~J.}\ \bibnamefont {Anders}},
  \bibinfo {author} {\bibfnamefont {T.}~\bibnamefont {Hartung}}, \bibinfo
  {author} {\bibfnamefont {K.}~\bibnamefont {Jansen}}, \bibinfo {author}
  {\bibfnamefont {P.}~\bibnamefont {Kessel}},\ and\ \bibinfo {author}
  {\bibfnamefont {S.}~\bibnamefont {Nakajima}},\ }\bibfield  {title} {\bibinfo
  {title} {{Detecting and mitigating mode-collapse for flow-based sampling of
  lattice field theories}},\ }\href
  {https://doi.org/10.1103/PhysRevD.108.114501} {\bibfield  {journal} {\bibinfo
   {journal} {Phys. Rev. D}\ }\textbf {\bibinfo {volume} {108}},\ \bibinfo
  {pages} {114501} (\bibinfo {year} {2023})},\ \Eprint
  {https://arxiv.org/abs/2302.14082} {arXiv:2302.14082 [hep-lat]} \BibitemShut
  {NoStop}%
\bibitem [{\citenamefont {Batrouni}\ \emph {et~al.}(1985)\citenamefont
  {Batrouni}, \citenamefont {Katz}, \citenamefont {Kronfeld}, \citenamefont
  {Lepage}, \citenamefont {Svetitsky},\ and\ \citenamefont
  {Wilson}}]{Batrouni:1985jn}%
  \BibitemOpen
  \bibfield  {author} {\bibinfo {author} {\bibfnamefont {G.~G.}\ \bibnamefont
  {Batrouni}}, \bibinfo {author} {\bibfnamefont {G.~R.}\ \bibnamefont {Katz}},
  \bibinfo {author} {\bibfnamefont {A.~S.}\ \bibnamefont {Kronfeld}}, \bibinfo
  {author} {\bibfnamefont {G.~P.}\ \bibnamefont {Lepage}}, \bibinfo {author}
  {\bibfnamefont {B.}~\bibnamefont {Svetitsky}},\ and\ \bibinfo {author}
  {\bibfnamefont {K.~G.}\ \bibnamefont {Wilson}},\ }\bibfield  {title}
  {\bibinfo {title} {{Langevin Simulations of Lattice Field Theories}},\ }\href
  {https://doi.org/10.1103/PhysRevD.32.2736} {\bibfield  {journal} {\bibinfo
  {journal} {Phys. Rev. D}\ }\textbf {\bibinfo {volume} {32}},\ \bibinfo
  {pages} {2736} (\bibinfo {year} {1985})}\BibitemShut {NoStop}%
\bibitem [{\citenamefont {Mallat}(2009)}]{Mallat:2009}%
  \BibitemOpen
  \bibfield  {author} {\bibinfo {author} {\bibfnamefont {S.}~\bibnamefont
  {Mallat}},\ }\href {https://doi.org/10.1016/B978-0-12-374370-1.X0001-8}
  {\emph {\bibinfo {title} {{A Wavelet Tour of Signal Processing: The Sparse
  Way}}}},\ \bibinfo {edition} {3rd}\ ed.\ (\bibinfo  {publisher} {Elsevier},\
  \bibinfo {year} {2009})\BibitemShut {NoStop}%
\bibitem [{\citenamefont {Kadanoff}(1966)}]{Kadanoff:1966wm}%
  \BibitemOpen
  \bibfield  {author} {\bibinfo {author} {\bibfnamefont {L.~P.}\ \bibnamefont
  {Kadanoff}},\ }\bibfield  {title} {\bibinfo {title} {{Scaling laws for Ising
  models near $T_c$}},\ }\href
  {https://doi.org/10.1103/PhysicsPhysiqueFizika.2.263} {\bibfield  {journal}
  {\bibinfo  {journal} {Physics Physique Fizika}\ }\textbf {\bibinfo {volume}
  {2}},\ \bibinfo {pages} {263} (\bibinfo {year} {1966})}\BibitemShut {NoStop}%
\bibitem [{\citenamefont {Kingma}\ and\ \citenamefont
  {Dhariwal}(2018)}]{Kingma:2018gyr}%
  \BibitemOpen
  \bibfield  {author} {\bibinfo {author} {\bibfnamefont {D.~P.}\ \bibnamefont
  {Kingma}}\ and\ \bibinfo {author} {\bibfnamefont {P.}~\bibnamefont
  {Dhariwal}},\ }\bibfield  {title} {\bibinfo {title} {{Glow: Generative Flow
  with Invertible 1x1 Convolutions}},\ }\Eprint
  {https://arxiv.org/abs/1807.03039} {arXiv:1807.03039 [stat.ML]}  (\bibinfo
  {year} {2018})\BibitemShut {NoStop}%
\bibitem [{\citenamefont {Finkenrath}(2022)}]{Finkenrath:2022ogg}%
  \BibitemOpen
  \bibfield  {author} {\bibinfo {author} {\bibfnamefont {J.}~\bibnamefont
  {Finkenrath}},\ }\bibfield  {title} {\bibinfo {title} {{Tackling critical
  slowing down using global correction steps with equivariant flows: the case
  of the Schwinger model}},\ }\Eprint {https://arxiv.org/abs/2201.02216}
  {arXiv:2201.02216 [hep-lat]}  (\bibinfo {year} {2022})\BibitemShut {NoStop}%
\bibitem [{\citenamefont {Komijani}\ and\ \citenamefont
  {Marinkovi{\'c}}(2023)}]{Komijani:2023fzy}%
  \BibitemOpen
  \bibfield  {author} {\bibinfo {author} {\bibfnamefont {J.}~\bibnamefont
  {Komijani}}\ and\ \bibinfo {author} {\bibfnamefont {M.~K.}\ \bibnamefont
  {Marinkovi{\'c}}},\ }\bibfield  {title} {\bibinfo {title} {{Generative models
  for scalar field theories: how to deal with poor scaling?}},\ }\href
  {https://doi.org/10.22323/1.430.0019} {\bibfield  {journal} {\bibinfo
  {journal} {PoS}\ }\textbf {\bibinfo {volume} {LATTICE2022}},\ \bibinfo
  {pages} {019} (\bibinfo {year} {2023})},\ \Eprint
  {https://arxiv.org/abs/2301.01504} {arXiv:2301.01504 [hep-lat]} \BibitemShut
  {NoStop}%
\bibitem [{\citenamefont {Abbott}\ \emph {et~al.}(2023)\citenamefont {Abbott}
  \emph {et~al.}}]{Abbott:2022zsh}%
  \BibitemOpen
  \bibfield  {author} {\bibinfo {author} {\bibfnamefont {R.}~\bibnamefont
  {Abbott}} \emph {et~al.},\ }\bibfield  {title} {\bibinfo {title} {{Aspects of
  scaling and scalability for flow-based sampling of lattice QCD}},\ }\href
  {https://doi.org/10.1140/epja/s10050-023-01154-w} {\bibfield  {journal}
  {\bibinfo  {journal} {Eur. Phys. J. A}\ }\textbf {\bibinfo {volume} {59}},\
  \bibinfo {pages} {257} (\bibinfo {year} {2023})},\ \Eprint
  {https://arxiv.org/abs/2211.07541} {arXiv:2211.07541 [hep-lat]} \BibitemShut
  {NoStop}%
\bibitem [{\citenamefont {Dinh}\ \emph {et~al.}(2016)\citenamefont {Dinh},
  \citenamefont {Sohl-Dickstein},\ and\ \citenamefont {Bengio}}]{Dinh:2016pgf}%
  \BibitemOpen
  \bibfield  {author} {\bibinfo {author} {\bibfnamefont {L.}~\bibnamefont
  {Dinh}}, \bibinfo {author} {\bibfnamefont {J.}~\bibnamefont
  {Sohl-Dickstein}},\ and\ \bibinfo {author} {\bibfnamefont {S.}~\bibnamefont
  {Bengio}},\ }\bibfield  {title} {\bibinfo {title} {{Density estimation using
  Real NVP}},\ }\Eprint {https://arxiv.org/abs/1605.08803} {arXiv:1605.08803
  [cs.LG]}  (\bibinfo {year} {2016})\BibitemShut {NoStop}%
\bibitem [{\citenamefont {Hu}\ \emph {et~al.}(2022)\citenamefont {Hu},
  \citenamefont {Wu}, \citenamefont {You}, \citenamefont {Olshausen},\ and\
  \citenamefont {Chen}}]{Hu:2020fbc}%
  \BibitemOpen
  \bibfield  {author} {\bibinfo {author} {\bibfnamefont {H.-Y.}\ \bibnamefont
  {Hu}}, \bibinfo {author} {\bibfnamefont {D.}~\bibnamefont {Wu}}, \bibinfo
  {author} {\bibfnamefont {Y.-Z.}\ \bibnamefont {You}}, \bibinfo {author}
  {\bibfnamefont {B.}~\bibnamefont {Olshausen}},\ and\ \bibinfo {author}
  {\bibfnamefont {Y.}~\bibnamefont {Chen}},\ }\bibfield  {title} {\bibinfo
  {title} {{RG-Flow: a hierarchical and explainable flow model based on
  renormalization group and sparse prior}},\ }\href
  {https://doi.org/10.1088/2632-2153/ac8393} {\bibfield  {journal} {\bibinfo
  {journal} {Mach. Learn. Sci. Tech.}\ }\textbf {\bibinfo {volume} {3}},\
  \bibinfo {pages} {035009} (\bibinfo {year} {2022})},\ \Eprint
  {https://arxiv.org/abs/2010.00029} {arXiv:2010.00029 [cs.LG]} \BibitemShut
  {NoStop}%
\bibitem [{\citenamefont {Yu}\ \emph {et~al.}(2020)\citenamefont {Yu},
  \citenamefont {Derpanis},\ and\ \citenamefont {Brubaker}}]{Yu:2020wfl}%
  \BibitemOpen
  \bibfield  {author} {\bibinfo {author} {\bibfnamefont {J.~J.}\ \bibnamefont
  {Yu}}, \bibinfo {author} {\bibfnamefont {K.~G.}\ \bibnamefont {Derpanis}},\
  and\ \bibinfo {author} {\bibfnamefont {M.~A.}\ \bibnamefont {Brubaker}},\
  }\bibfield  {title} {\bibinfo {title} {{Wavelet Flow: Fast Training of High
  Resolution Normalizing Flows}},\ }\Eprint {https://arxiv.org/abs/2010.13821}
  {arXiv:2010.13821 [cs.CV]}  (\bibinfo {year} {2020})\BibitemShut {NoStop}%
\bibitem [{\citenamefont {Guth}\ \emph {et~al.}(2022)\citenamefont {Guth},
  \citenamefont {Coste}, \citenamefont {De~Bortoli},\ and\ \citenamefont
  {Mallat}}]{Guth:2022wsg}%
  \BibitemOpen
  \bibfield  {author} {\bibinfo {author} {\bibfnamefont {F.}~\bibnamefont
  {Guth}}, \bibinfo {author} {\bibfnamefont {S.}~\bibnamefont {Coste}},
  \bibinfo {author} {\bibfnamefont {V.}~\bibnamefont {De~Bortoli}},\ and\
  \bibinfo {author} {\bibfnamefont {S.}~\bibnamefont {Mallat}},\ }\bibfield
  {title} {\bibinfo {title} {{Wavelet Score-Based Generative Modeling}},\
  }\Eprint {https://arxiv.org/abs/2208.05003} {arXiv:2208.05003 [cs.LG]}
  (\bibinfo {year} {2022})\BibitemShut {NoStop}%
\bibitem [{\citenamefont {Li}\ and\ \citenamefont {Wang}(2018)}]{Li:2018ihr}%
  \BibitemOpen
  \bibfield  {author} {\bibinfo {author} {\bibfnamefont {S.-H.}\ \bibnamefont
  {Li}}\ and\ \bibinfo {author} {\bibfnamefont {L.}~\bibnamefont {Wang}},\
  }\bibfield  {title} {\bibinfo {title} {{Neural Network Renormalization
  Group}},\ }\href {https://doi.org/10.1103/PhysRevLett.121.260601} {\bibfield
  {journal} {\bibinfo  {journal} {Phys. Rev. Lett.}\ }\textbf {\bibinfo
  {volume} {121}},\ \bibinfo {pages} {260601} (\bibinfo {year} {2018})},\
  \Eprint {https://arxiv.org/abs/1802.02840} {arXiv:1802.02840
  [cond-mat.stat-mech]} \BibitemShut {NoStop}%
\bibitem [{\citenamefont {Bachtis}\ \emph {et~al.}(2022)\citenamefont
  {Bachtis}, \citenamefont {Aarts}, \citenamefont {Di~Renzo},\ and\
  \citenamefont {Lucini}}]{Bachtis:2021eww}%
  \BibitemOpen
  \bibfield  {author} {\bibinfo {author} {\bibfnamefont {D.}~\bibnamefont
  {Bachtis}}, \bibinfo {author} {\bibfnamefont {G.}~\bibnamefont {Aarts}},
  \bibinfo {author} {\bibfnamefont {F.}~\bibnamefont {Di~Renzo}},\ and\
  \bibinfo {author} {\bibfnamefont {B.}~\bibnamefont {Lucini}},\ }\bibfield
  {title} {\bibinfo {title} {{Inverse Renormalization Group in Quantum Field
  Theory}},\ }\href {https://doi.org/10.1103/PhysRevLett.128.081603} {\bibfield
   {journal} {\bibinfo  {journal} {Phys. Rev. Lett.}\ }\textbf {\bibinfo
  {volume} {128}},\ \bibinfo {pages} {081603} (\bibinfo {year} {2022})},\
  \Eprint {https://arxiv.org/abs/2107.00466} {arXiv:2107.00466 [hep-lat]}
  \BibitemShut {NoStop}%
\bibitem [{\citenamefont {Bia{\l}as}\ \emph {et~al.}(2022)\citenamefont
  {Bia{\l}as}, \citenamefont {Korcyl},\ and\ \citenamefont
  {Stebel}}]{Bialas:2022qbs}%
  \BibitemOpen
  \bibfield  {author} {\bibinfo {author} {\bibfnamefont {P.}~\bibnamefont
  {Bia{\l}as}}, \bibinfo {author} {\bibfnamefont {P.}~\bibnamefont {Korcyl}},\
  and\ \bibinfo {author} {\bibfnamefont {T.}~\bibnamefont {Stebel}},\
  }\bibfield  {title} {\bibinfo {title} {{Hierarchical autoregressive neural
  networks for statistical systems}},\ }\href
  {https://doi.org/10.1016/j.cpc.2022.108502} {\bibfield  {journal} {\bibinfo
  {journal} {Comput. Phys. Commun.}\ }\textbf {\bibinfo {volume} {281}},\
  \bibinfo {pages} {108502} (\bibinfo {year} {2022})},\ \Eprint
  {https://arxiv.org/abs/2203.10989} {arXiv:2203.10989 [cond-mat.stat-mech]}
  \BibitemShut {NoStop}%
\bibitem [{\citenamefont {Marchand}\ \emph {et~al.}(2023)\citenamefont
  {Marchand}, \citenamefont {Ozawa}, \citenamefont {Biroli},\ and\
  \citenamefont {Mallat}}]{Marchand:2022fxp}%
  \BibitemOpen
  \bibfield  {author} {\bibinfo {author} {\bibfnamefont {T.}~\bibnamefont
  {Marchand}}, \bibinfo {author} {\bibfnamefont {M.}~\bibnamefont {Ozawa}},
  \bibinfo {author} {\bibfnamefont {G.}~\bibnamefont {Biroli}},\ and\ \bibinfo
  {author} {\bibfnamefont {S.}~\bibnamefont {Mallat}},\ }\bibfield  {title}
  {\bibinfo {title} {{Multiscale Data-Driven Energy Estimation and
  Generation}},\ }\href {https://doi.org/10.1103/PhysRevX.13.041038} {\bibfield
   {journal} {\bibinfo  {journal} {Phys. Rev. X}\ }\textbf {\bibinfo {volume}
  {13}},\ \bibinfo {pages} {041038} (\bibinfo {year} {2023})},\ \Eprint
  {https://arxiv.org/abs/2207.04941} {arXiv:2207.04941 [cond-mat.stat-mech]}
  \BibitemShut {NoStop}%
\bibitem [{\citenamefont {Lempereur}\ and\ \citenamefont
  {Mallat}(2024)}]{Lempereur:2024hfe}%
  \BibitemOpen
  \bibfield  {author} {\bibinfo {author} {\bibfnamefont {E.}~\bibnamefont
  {Lempereur}}\ and\ \bibinfo {author} {\bibfnamefont {S.}~\bibnamefont
  {Mallat}},\ }\bibfield  {title} {\bibinfo {title} {{Hierarchic Flows to
  Estimate and Sample High-dimensional Probabilities}},\ }\Eprint
  {https://arxiv.org/abs/2405.03468} {arXiv:2405.03468 [cs.LG]}  (\bibinfo
  {year} {2024})\BibitemShut {NoStop}%
\bibitem [{\citenamefont {Abbott}\ \emph {et~al.}(2024)\citenamefont {Abbott},
  \citenamefont {Albergo}, \citenamefont {Boyda}, \citenamefont {Hackett},
  \citenamefont {Kanwar}, \citenamefont {Romero-L{\'o}pez}, \citenamefont
  {Shanahan},\ and\ \citenamefont {Urban}}]{Abbott:2024knk}%
  \BibitemOpen
  \bibfield  {author} {\bibinfo {author} {\bibfnamefont {R.}~\bibnamefont
  {Abbott}}, \bibinfo {author} {\bibfnamefont {M.~S.}\ \bibnamefont {Albergo}},
  \bibinfo {author} {\bibfnamefont {D.}~\bibnamefont {Boyda}}, \bibinfo
  {author} {\bibfnamefont {D.~C.}\ \bibnamefont {Hackett}}, \bibinfo {author}
  {\bibfnamefont {G.}~\bibnamefont {Kanwar}}, \bibinfo {author} {\bibfnamefont
  {F.}~\bibnamefont {Romero-L{\'o}pez}}, \bibinfo {author} {\bibfnamefont
  {P.~E.}\ \bibnamefont {Shanahan}},\ and\ \bibinfo {author} {\bibfnamefont
  {J.~M.}\ \bibnamefont {Urban}},\ }\bibfield  {title} {\bibinfo {title}
  {{Multiscale Normalizing Flows for Gauge Theories}},\ }\href
  {https://doi.org/10.22323/1.453.0035} {\bibfield  {journal} {\bibinfo
  {journal} {PoS}\ }\textbf {\bibinfo {volume} {LATTICE2023}},\ \bibinfo
  {pages} {035} (\bibinfo {year} {2024})},\ \Eprint
  {https://arxiv.org/abs/2404.10819} {arXiv:2404.10819 [hep-lat]} \BibitemShut
  {NoStop}%
\bibitem [{\citenamefont {Bauer}\ \emph {et~al.}(2025)\citenamefont {Bauer},
  \citenamefont {Kapust}, \citenamefont {Pawlowski},\ and\ \citenamefont
  {Temmen}}]{Bauer:2024byr}%
  \BibitemOpen
  \bibfield  {author} {\bibinfo {author} {\bibfnamefont {M.}~\bibnamefont
  {Bauer}}, \bibinfo {author} {\bibfnamefont {R.}~\bibnamefont {Kapust}},
  \bibinfo {author} {\bibfnamefont {J.~M.}\ \bibnamefont {Pawlowski}},\ and\
  \bibinfo {author} {\bibfnamefont {F.~L.}\ \bibnamefont {Temmen}},\ }\bibfield
   {title} {\bibinfo {title} {{Super-resolving normalising flows for lattice
  field theories}},\ }\href {https://doi.org/10.21468/SciPostPhys.19.3.077}
  {\bibfield  {journal} {\bibinfo  {journal} {SciPost Phys.}\ }\textbf
  {\bibinfo {volume} {19}},\ \bibinfo {pages} {077} (\bibinfo {year} {2025})},\
  \Eprint {https://arxiv.org/abs/2412.12842} {arXiv:2412.12842 [hep-lat]}
  \BibitemShut {NoStop}%
\bibitem [{\citenamefont {Singha}\ \emph {et~al.}(2026)\citenamefont {Singha},
  \citenamefont {Kauffmann}, \citenamefont {Cellini}, \citenamefont {Jansen},\
  and\ \citenamefont {Nakajima}}]{Singha:2026slc}%
  \BibitemOpen
  \bibfield  {author} {\bibinfo {author} {\bibfnamefont {A.}~\bibnamefont
  {Singha}}, \bibinfo {author} {\bibfnamefont {J.}~\bibnamefont {Kauffmann}},
  \bibinfo {author} {\bibfnamefont {E.}~\bibnamefont {Cellini}}, \bibinfo
  {author} {\bibfnamefont {K.}~\bibnamefont {Jansen}},\ and\ \bibinfo {author}
  {\bibfnamefont {S.}~\bibnamefont {Nakajima}},\ }\bibfield  {title} {\bibinfo
  {title} {{Scalable generative sampling and multilevel estimation for lattice
  field theories near criticality}},\ }\href
  {https://doi.org/10.1103/jjss-lwzv} {\bibfield  {journal} {\bibinfo
  {journal} {Phys. Rev. D}\ }\textbf {\bibinfo {volume} {114}},\ \bibinfo
  {pages} {074515} (\bibinfo {year} {2026})},\ \Eprint
  {https://arxiv.org/abs/2604.10209} {arXiv:2604.10209 [hep-lat]} \BibitemShut
  {NoStop}%
\bibitem [{\citenamefont {Merali}\ \emph {et~al.}(2026)\citenamefont {Merali},
  \citenamefont {Larson}, \citenamefont {Khatami},\ and\ \citenamefont
  {Scalettar}}]{Merali:2026osa}%
  \BibitemOpen
  \bibfield  {author} {\bibinfo {author} {\bibfnamefont {E.}~\bibnamefont
  {Merali}}, \bibinfo {author} {\bibfnamefont {R.}~\bibnamefont {Larson}},
  \bibinfo {author} {\bibfnamefont {E.}~\bibnamefont {Khatami}},\ and\ \bibinfo
  {author} {\bibfnamefont {R.~T.}\ \bibnamefont {Scalettar}},\ }\bibfield
  {title} {\bibinfo {title} {{The Blume-Capel Model as a $\phi^6$ Field Theory:
  A Monte Carlo and Flow Model Study}},\ }\Eprint
  {https://arxiv.org/abs/2610.20982} {arXiv:2610.20982 [cond-mat.stat-mech]}
  (\bibinfo {year} {2026})\BibitemShut {NoStop}%
\bibitem [{\citenamefont {Cellini}\ \emph {et~al.}(2026)\citenamefont
  {Cellini}, \citenamefont {Kanwar},\ and\ \citenamefont
  {Widyanto}}]{Cellini:2026yqc}%
  \BibitemOpen
  \bibfield  {author} {\bibinfo {author} {\bibfnamefont {E.}~\bibnamefont
  {Cellini}}, \bibinfo {author} {\bibfnamefont {G.}~\bibnamefont {Kanwar}},\
  and\ \bibinfo {author} {\bibfnamefont {S.}~\bibnamefont {Widyanto}},\
  }\bibfield  {title} {\bibinfo {title} {{Learning the real-space
  renormalisation group via the flow-improved Jarzynski equality}},\ }\Eprint
  {https://arxiv.org/abs/2612.06428} {arXiv:2612.06428 [hep-lat]}  (\bibinfo
  {year} {2026})\BibitemShut {NoStop}%
\bibitem [{\citenamefont {Gerdes}\ \emph {et~al.}(2023)\citenamefont {Gerdes},
  \citenamefont {de~Haan}, \citenamefont {Rainone}, \citenamefont {Bondesan},\
  and\ \citenamefont {Cheng}}]{Gerdes:2022eve}%
  \BibitemOpen
  \bibfield  {author} {\bibinfo {author} {\bibfnamefont {M.}~\bibnamefont
  {Gerdes}}, \bibinfo {author} {\bibfnamefont {P.}~\bibnamefont {de~Haan}},
  \bibinfo {author} {\bibfnamefont {C.}~\bibnamefont {Rainone}}, \bibinfo
  {author} {\bibfnamefont {R.}~\bibnamefont {Bondesan}},\ and\ \bibinfo
  {author} {\bibfnamefont {M.~C.~N.}\ \bibnamefont {Cheng}},\ }\bibfield
  {title} {\bibinfo {title} {{Learning lattice quantum field theories with
  equivariant continuous flows}},\ }\href
  {https://doi.org/10.21468/SciPostPhys.15.6.238} {\bibfield  {journal}
  {\bibinfo  {journal} {SciPost Phys.}\ }\textbf {\bibinfo {volume} {15}},\
  \bibinfo {pages} {238} (\bibinfo {year} {2023})},\ \Eprint
  {https://arxiv.org/abs/2207.00283} {arXiv:2207.00283 [hep-lat]} \BibitemShut
  {NoStop}%
\bibitem [{\citenamefont {Chakraborty}\ \emph {et~al.}(2026)\citenamefont
  {Chakraborty}, \citenamefont {Mathur},\ and\ \citenamefont
  {Basak}}]{Chakraborty:2026xbv}%
  \BibitemOpen
  \bibfield  {author} {\bibinfo {author} {\bibfnamefont {D.}~\bibnamefont
  {Chakraborty}}, \bibinfo {author} {\bibfnamefont {N.}~\bibnamefont
  {Mathur}},\ and\ \bibinfo {author} {\bibfnamefont {M.}~\bibnamefont
  {Basak}},\ }\bibfield  {title} {\bibinfo {title} {{Gauge-Covariant Wavelets
  for Quark-Propagator Sparsening and Distillation in Lattice QCD}},\ }\Eprint
  {https://arxiv.org/abs/2610.23207} {arXiv:2610.23207 [hep-lat]}  (\bibinfo
  {year} {2026})\BibitemShut {NoStop}%
\end{thebibliography}

\begin{thebibliography}{12}%
\makeatletter
\providecommand \@ifxundefined [1]{%
 \@ifx{#1\undefined}
}%
\providecommand \@ifnum [1]{%
 \ifnum #1\expandafter \@firstoftwo
 \else \expandafter \@secondoftwo
 \fi
}%
\providecommand \@ifx [1]{%
 \ifx #1\expandafter \@firstoftwo
 \else \expandafter \@secondoftwo
 \fi
}%
\providecommand \natexlab [1]{#1}%
\providecommand \enquote  [1]{``#1''}%
\providecommand \bibnamefont  [1]{#1}%
\providecommand \bibfnamefont [1]{#1}%
\providecommand \citenamefont [1]{#1}%
\providecommand \href@noop [0]{\@secondoftwo}%
\providecommand \href [0]{\begingroup \@sanitize@url \@href}%
\providecommand \@href[1]{\@@startlink{#1}\@@href}%
\providecommand \@@href[1]{\endgroup#1\@@endlink}%
\providecommand \@sanitize@url [0]{\catcode `\\12\catcode `\$12\catcode
  `\&12\catcode `\#12\catcode `\^12\catcode `\_12\catcode `\%12\relax}%
\providecommand \@@startlink[1]{}%
\providecommand \@@endlink[0]{}%
\providecommand \url  [0]{\begingroup\@sanitize@url \@url }%
\providecommand \@url [1]{\endgroup\@href {#1}{\urlprefix }}%
\providecommand \urlprefix  [0]{URL }%
\providecommand \Eprint [0]{\href }%
\providecommand \doibase [0]{https://doi.org/}%
\providecommand \selectlanguage [0]{\@gobble}%
\providecommand \bibinfo  [0]{\@secondoftwo}%
\providecommand \bibfield  [0]{\@secondoftwo}%
\providecommand \translation [1]{[#1]}%
\providecommand \BibitemOpen [0]{}%
\providecommand \bibitemStop [0]{}%
\providecommand \bibitemNoStop [0]{.\EOS\space}%
\providecommand \EOS [0]{\spacefactor3000\relax}%
\providecommand \BibitemShut  [1]{\csname bibitem#1\endcsname}%
\let\auto@bib@innerbib\@empty
%
\bibitem [{\citenamefont {Duane}\ \emph {et~al.}(1987)\citenamefont {Duane},
  \citenamefont {Kennedy}, \citenamefont {Pendleton},\ and\ \citenamefont
  {Roweth}}]{S-Duane:1987de}%
  \BibitemOpen
  \bibfield  {author} {\bibinfo {author} {\bibfnamefont {S.}~\bibnamefont
  {Duane}}, \bibinfo {author} {\bibfnamefont {A.~D.}\ \bibnamefont {Kennedy}},
  \bibinfo {author} {\bibfnamefont {B.~J.}\ \bibnamefont {Pendleton}},\ and\
  \bibinfo {author} {\bibfnamefont {D.}~\bibnamefont {Roweth}},\ }\bibfield
  {title} {\bibinfo {title} {{Hybrid Monte Carlo}},\ }\href
  {https://doi.org/10.1016/0370-2693(87)91197-X} {\bibfield  {journal}
  {\bibinfo  {journal} {Phys. Lett. B}\ }\textbf {\bibinfo {volume} {195}},\
  \bibinfo {pages} {216} (\bibinfo {year} {1987})}\BibitemShut {NoStop}%
\bibitem [{\citenamefont {Omelyan}\ \emph {et~al.}(2003)\citenamefont
  {Omelyan}, \citenamefont {Mryglod},\ and\ \citenamefont
  {Folk}}]{S-Omelyan:2002qkh}%
  \BibitemOpen
  \bibfield  {author} {\bibinfo {author} {\bibfnamefont {I.~P.}\ \bibnamefont
  {Omelyan}}, \bibinfo {author} {\bibfnamefont {I.~M.}\ \bibnamefont
  {Mryglod}},\ and\ \bibinfo {author} {\bibfnamefont {R.}~\bibnamefont
  {Folk}},\ }\bibfield  {title} {\bibinfo {title} {{Symplectic analytically
  integrable decomposition algorithms: classification, derivation, and
  application to molecular dynamics, quantum and celestial mechanics
  simulations}},\ }\href {https://doi.org/10.1016/S0010-4655(02)00754-3}
  {\bibfield  {journal} {\bibinfo  {journal} {Comput. Phys. Commun.}\ }\textbf
  {\bibinfo {volume} {151}},\ \bibinfo {pages} {272} (\bibinfo {year}
  {2003})}\BibitemShut {NoStop}%
\bibitem [{\citenamefont {Batrouni}\ \emph {et~al.}(1985)\citenamefont
  {Batrouni}, \citenamefont {Katz}, \citenamefont {Kronfeld}, \citenamefont
  {Lepage}, \citenamefont {Svetitsky},\ and\ \citenamefont
  {Wilson}}]{S-Batrouni:1985jn}%
  \BibitemOpen
  \bibfield  {author} {\bibinfo {author} {\bibfnamefont {G.~G.}\ \bibnamefont
  {Batrouni}}, \bibinfo {author} {\bibfnamefont {G.~R.}\ \bibnamefont {Katz}},
  \bibinfo {author} {\bibfnamefont {A.~S.}\ \bibnamefont {Kronfeld}}, \bibinfo
  {author} {\bibfnamefont {G.~P.}\ \bibnamefont {Lepage}}, \bibinfo {author}
  {\bibfnamefont {B.}~\bibnamefont {Svetitsky}},\ and\ \bibinfo {author}
  {\bibfnamefont {K.~G.}\ \bibnamefont {Wilson}},\ }\bibfield  {title}
  {\bibinfo {title} {{Langevin Simulations of Lattice Field Theories}},\ }\href
  {https://doi.org/10.1103/PhysRevD.32.2736} {\bibfield  {journal} {\bibinfo
  {journal} {Phys. Rev. D}\ }\textbf {\bibinfo {volume} {32}},\ \bibinfo
  {pages} {2736} (\bibinfo {year} {1985})}\BibitemShut {NoStop}%
\bibitem [{\citenamefont {Brower}\ and\ \citenamefont
  {Tamayo}(1989)}]{S-Brower:1989mt}%
  \BibitemOpen
  \bibfield  {author} {\bibinfo {author} {\bibfnamefont {R.~C.}\ \bibnamefont
  {Brower}}\ and\ \bibinfo {author} {\bibfnamefont {P.}~\bibnamefont
  {Tamayo}},\ }\bibfield  {title} {\bibinfo {title} {{Embedded Dynamics for
  $\phi^4$ Theory}},\ }\href {https://doi.org/10.1103/PhysRevLett.62.1087}
  {\bibfield  {journal} {\bibinfo  {journal} {Phys. Rev. Lett.}\ }\textbf
  {\bibinfo {volume} {62}},\ \bibinfo {pages} {1087} (\bibinfo {year}
  {1989})}\BibitemShut {NoStop}%
\bibitem [{\citenamefont {Madras}\ and\ \citenamefont
  {Sokal}(1988)}]{S-Madras:1988ei}%
  \BibitemOpen
  \bibfield  {author} {\bibinfo {author} {\bibfnamefont {N.}~\bibnamefont
  {Madras}}\ and\ \bibinfo {author} {\bibfnamefont {A.~D.}\ \bibnamefont
  {Sokal}},\ }\bibfield  {title} {\bibinfo {title} {{The Pivot algorithm: a
  highly efficient Monte Carlo method for selfavoiding walk}},\ }\href
  {https://doi.org/10.1007/BF01022990} {\bibfield  {journal} {\bibinfo
  {journal} {J. Statist. Phys.}\ }\textbf {\bibinfo {volume} {50}},\ \bibinfo
  {pages} {109} (\bibinfo {year} {1988})}\BibitemShut {NoStop}%
\bibitem [{\citenamefont {Del~Debbio}\ \emph {et~al.}(2021)\citenamefont
  {Del~Debbio}, \citenamefont {Rossney},\ and\ \citenamefont
  {Wilson}}]{S-DelDebbio:2021qwf}%
  \BibitemOpen
  \bibfield  {author} {\bibinfo {author} {\bibfnamefont {L.}~\bibnamefont
  {Del~Debbio}}, \bibinfo {author} {\bibfnamefont {J.~M.}\ \bibnamefont
  {Rossney}},\ and\ \bibinfo {author} {\bibfnamefont {M.}~\bibnamefont
  {Wilson}},\ }\bibfield  {title} {\bibinfo {title} {{Efficient modeling of
  trivializing maps for lattice $\phi^4$ theory using normalizing flows: A
  first look at scalability}},\ }\href
  {https://doi.org/10.1103/PhysRevD.104.094507} {\bibfield  {journal} {\bibinfo
   {journal} {Phys. Rev. D}\ }\textbf {\bibinfo {volume} {104}},\ \bibinfo
  {pages} {094507} (\bibinfo {year} {2021})},\ \Eprint
  {https://arxiv.org/abs/2105.12481} {arXiv:2105.12481 [hep-lat]} \BibitemShut
  {NoStop}%
\bibitem [{\citenamefont {Singha}\ \emph
  {et~al.}(2026{\natexlab{a}})\citenamefont {Singha}, \citenamefont
  {Kauffmann}, \citenamefont {Cellini}, \citenamefont {Jansen},\ and\
  \citenamefont {Nakajima}}]{S-Singha:2026slc}%
  \BibitemOpen
  \bibfield  {author} {\bibinfo {author} {\bibfnamefont {A.}~\bibnamefont
  {Singha}}, \bibinfo {author} {\bibfnamefont {J.}~\bibnamefont {Kauffmann}},
  \bibinfo {author} {\bibfnamefont {E.}~\bibnamefont {Cellini}}, \bibinfo
  {author} {\bibfnamefont {K.}~\bibnamefont {Jansen}},\ and\ \bibinfo {author}
  {\bibfnamefont {S.}~\bibnamefont {Nakajima}},\ }\bibfield  {title} {\bibinfo
  {title} {{Scalable generative sampling and multilevel estimation for lattice
  field theories near criticality}},\ }\href
  {https://doi.org/10.1103/jjss-lwzv} {\bibfield  {journal} {\bibinfo
  {journal} {Phys. Rev. D}\ }\textbf {\bibinfo {volume} {114}},\ \bibinfo
  {pages} {074515} (\bibinfo {year} {2026}{\natexlab{a}})},\ \Eprint
  {https://arxiv.org/abs/2604.10209} {arXiv:2604.10209 [hep-lat]} \BibitemShut
  {NoStop}%
\bibitem [{\citenamefont {Singha}\ \emph
  {et~al.}(2026{\natexlab{b}})\citenamefont {Singha} \emph
  {et~al.}}]{S-Singha:2026code}%
  \BibitemOpen
  \bibfield  {author} {\bibinfo {author} {\bibfnamefont {A.}~\bibnamefont
  {Singha}} \emph {et~al.},\ }\href@noop {} {\bibinfo {title}
  {{multilevel\_phi4: code, trained models and evaluation data}}},\ \bibinfo
  {howpublished} {\url{https://git.tu-berlin.de/rigcs/phi4/multilevel_phi4},
  commit 6142f54} (\bibinfo {year} {2026}{\natexlab{b}})\BibitemShut {NoStop}%
\bibitem [{\citenamefont {Bauer}\ \emph {et~al.}(2025)\citenamefont {Bauer},
  \citenamefont {Kapust}, \citenamefont {Pawlowski},\ and\ \citenamefont
  {Temmen}}]{S-Bauer:2024byr}%
  \BibitemOpen
  \bibfield  {author} {\bibinfo {author} {\bibfnamefont {M.}~\bibnamefont
  {Bauer}}, \bibinfo {author} {\bibfnamefont {R.}~\bibnamefont {Kapust}},
  \bibinfo {author} {\bibfnamefont {J.~M.}\ \bibnamefont {Pawlowski}},\ and\
  \bibinfo {author} {\bibfnamefont {F.~L.}\ \bibnamefont {Temmen}},\ }\bibfield
   {title} {\bibinfo {title} {{Super-resolving normalising flows for lattice
  field theories}},\ }\href {https://doi.org/10.21468/SciPostPhys.19.3.077}
  {\bibfield  {journal} {\bibinfo  {journal} {SciPost Phys.}\ }\textbf
  {\bibinfo {volume} {19}},\ \bibinfo {pages} {077} (\bibinfo {year} {2025})},\
  \Eprint {https://arxiv.org/abs/2412.12842} {arXiv:2412.12842 [hep-lat]}
  \BibitemShut {NoStop}%
\bibitem [{\citenamefont {Gerdes}\ \emph {et~al.}(2023)\citenamefont {Gerdes},
  \citenamefont {de~Haan}, \citenamefont {Rainone}, \citenamefont {Bondesan},\
  and\ \citenamefont {Cheng}}]{S-Gerdes:2022eve}%
  \BibitemOpen
  \bibfield  {author} {\bibinfo {author} {\bibfnamefont {M.}~\bibnamefont
  {Gerdes}}, \bibinfo {author} {\bibfnamefont {P.}~\bibnamefont {de~Haan}},
  \bibinfo {author} {\bibfnamefont {C.}~\bibnamefont {Rainone}}, \bibinfo
  {author} {\bibfnamefont {R.}~\bibnamefont {Bondesan}},\ and\ \bibinfo
  {author} {\bibfnamefont {M.~C.~N.}\ \bibnamefont {Cheng}},\ }\bibfield
  {title} {\bibinfo {title} {{Learning lattice quantum field theories with
  equivariant continuous flows}},\ }\href
  {https://doi.org/10.21468/SciPostPhys.15.6.238} {\bibfield  {journal}
  {\bibinfo  {journal} {SciPost Phys.}\ }\textbf {\bibinfo {volume} {15}},\
  \bibinfo {pages} {238} (\bibinfo {year} {2023})},\ \Eprint
  {https://arxiv.org/abs/2207.00283} {arXiv:2207.00283 [hep-lat]} \BibitemShut
  {NoStop}%
\bibitem [{\citenamefont {Paszke}\ \emph {et~al.}(2019)\citenamefont {Paszke}
  \emph {et~al.}}]{S-Paszke:2019pyt}%
  \BibitemOpen
  \bibfield  {author} {\bibinfo {author} {\bibfnamefont {A.}~\bibnamefont
  {Paszke}} \emph {et~al.},\ }\bibfield  {title} {\bibinfo {title} {{PyTorch:
  An Imperative Style, High-Performance Deep Learning Library}},\ }in\
  \href@noop {} {\emph {\bibinfo {booktitle} {{Advances in Neural Information
  Processing Systems 32}}}}\ (\bibinfo {year} {2019})\ pp.\ \bibinfo {pages}
  {8024--8035},\ \Eprint {https://arxiv.org/abs/1912.01703} {arXiv:1912.01703
  [cs.LG]} \BibitemShut {NoStop}%
\bibitem [{\citenamefont {Tillet}\ \emph {et~al.}(2019)\citenamefont {Tillet},
  \citenamefont {Kung},\ and\ \citenamefont {Cox}}]{S-Tillet:2019tri}%
  \BibitemOpen
  \bibfield  {author} {\bibinfo {author} {\bibfnamefont {P.}~\bibnamefont
  {Tillet}}, \bibinfo {author} {\bibfnamefont {H.~T.}\ \bibnamefont {Kung}},\
  and\ \bibinfo {author} {\bibfnamefont {D.}~\bibnamefont {Cox}},\ }\bibfield
  {title} {\bibinfo {title} {{Triton: An Intermediate Language and Compiler for
  Tiled Neural Network Computations}},\ }in\ \href
  {https://doi.org/10.1145/3315508.3329973} {\emph {\bibinfo {booktitle}
  {{Proceedings of the 3rd ACM SIGPLAN International Workshop on Machine
  Learning and Programming Languages}}}}\ (\bibinfo {year} {2019})\ pp.\
  \bibinfo {pages} {10--19}\BibitemShut {NoStop}%
\end{thebibliography}
\end{document}